\documentclass[journal,onecolumn]{IEEEtran}

\usepackage[english]{babel}
\usepackage{tikz}
\usetikzlibrary{plotmarks}
\usepackage{mathtools}
\usepackage{amssymb}
\usepackage{dsfont}
\usepackage{graphicx}
\usepackage{amsthm}
\usepackage[hidelinks]{hyperref}

\newcommand{\yy}{{y^n}}

\newcommand{\znorm}[1]{\left\lVert#1\right\rVert_{\mathbb{Z}}}
\newcommand{\xx}{{x^n}}
\newcommand{\XX}{{X^n}}
\newcommand{\zz}{{z^n}}
\newcommand{\btheta}{\boldsymbol{\theta}}
\newcommand{\vv}{{v^n}}
\DeclareMathOperator*{\argmin}{arg\,min}
\renewcommand{\aa}{{a^n}}
\newcommand{\BB}{\mathcal{B}}
\newcommand{\expect}{\mathop{\mathbb{E}}\displaylimits}
\newcommand{\MM}{\mathcal{M}}
\renewcommand{\AA}{\mathcal{A}}
\newcommand{\VV}{\mathcal{V}}
\newcommand{\DD}{\mathcal{D}}
\newcommand{\EE}{\mathcal{E}}
\newcommand{\vold}[2][d_n]{\mathrm{Vol}_{#1}\left(#2\right)}

\newcommand{\rank}[1]{\mathrm{rank}(#1)}
\newcommand{\im}[1]{\mathrm{Im}(#1)}
\newcommand{\sgn}[1]{\mathrm{sgn}\left(#1\right)}
\newcommand{\norm}[1]{\left\lVert#1\right\rVert}
\newcommand{\abs}[1]{\left|#1\right|}
\newcommand{\where}{\;\middle|\;}

\newcommand{\mcalTheta}{\varTheta}

\newtheorem{lemma}{Lemma}
\newtheorem{theorem}{Theorem}
\newtheorem{proposition}{Proposition}
\theoremstyle{remark}
\newtheorem{remark}{Remark}

\title{Feedback Capacity and Coding for Channels with Norm-Limited Deterministic Noise\thanks{The work of A. H. and O. S. was supported in part by the Israel Science Foundation (ISF) under grant 1096/23.}}
\author{Ariel Houri\thanks{Ariel Houri and Oron Sabag are with the Rachel and Selim Benin School of Computer Science and Engineering, The Hebrew University of Jerusalem, Jerusalem, Israel. Emails: \texttt{ariel.houri@mail.huji.ac.il} and \texttt{oron.sabag@mail.huji.ac.il}.}, Neri Merhav,
  and Oron Sabag\thanks{Neri Merhav is with the Andrew and Erna Viterbi Faculty of Electrical and Computer Engineering, Technion -- Israel Institute of Technology, Haifa, Israel. Email: \texttt{merhav@ee.technion.ac.il}.}}
\date{}

\begin{document}
\maketitle
\begin{abstract}
We study a real additive channel with noiseless feedback and deterministic noise subject to a power constraint $V$. We show that its feedback capacity is $\frac{1}{2}\log(1+P/V)$, where $P$ is the input power constraint averaged over messages and maximized over admissible noise sequences. Thus, feedback increases the zero non-feedback capacity when $P<V$ and leaves it unchanged when $P\geq V$. We further show that a class of linear feedback coding schemes with sublinear embedding dimension, which includes the Schalkwijk--Kailath (SK) scheme, cannot achieve rates exceeding $\frac{1}{2}\log(\max \{1, P/V\})$ and thus cannot achieve the feedback capacity. Our main result is a simple capacity-achieving feedback coding scheme, termed Signed--SK. The messages are partitioned into bins and each bin is assigned a time-dependent sign sequence based on the Hadamard matrix. The channel input is the SK coding rule multiplied by the sign assigned to the transmitted message's bin at each time. Thus, a simple nonlinear modification of the SK scheme achieves the full feedback capacity, overcoming the rate limitation of  linear schemes.
\end{abstract}


\section{Introduction}
\begin{figure}[t]
    \centering
    \resizebox{0.88\linewidth}{!}{%
    \begin{tikzpicture}[
        x=1cm,y=1cm,>=stealth,
        font=\small,
        block/.style={draw,minimum width=2cm,minimum height=1cm,align=center},
        every path/.style={line width=0.6pt}
    ]
        \node (message) at (-1.5,0) {$M\in\left[1:2^{nR}\right]$};
        \node[block] (encoder) at (2,0) {Encoder};
        \node[draw,circle,minimum size=0.65cm,inner sep=0pt] (sum) at (5,0) {$+$};
        \node (noise) at (5,1.3) {$v_i$};
        \coordinate (tap) at (6.5,0);
        \node[block] (decoder) at (9,0) {Decoder};
        \node[text height=2.25ex,text depth=0.75ex] (estimate) at (11,0) {$\hat M$};
        \node[block,minimum width=1.8cm,minimum height=0.7cm] (delay) at (4.25,-1.6) {Unit delay};
        \draw[->] (message) -- (encoder);
        \draw[->] (encoder) -- node[above] {$x_i$} (sum);
        \draw[->] (noise) -- (sum);
        \draw[->] (sum) -- node[above,pos=0.44] {$y_i$} (decoder);
        \draw[->] (decoder) -- (estimate);
        \fill (tap) circle (1.4pt);
        \draw[->] (tap) |- (delay.east);
        \draw[->] (delay.west) -| (encoder.south);
    \end{tikzpicture}%
    }
    \caption{An additive channel with noiseless feedback. At time $i$, the encoder uses the message $M$ and past outputs $y^{i-1}$ to produce $x_i$.}
    \label{fig:feedback_channel}
\end{figure}
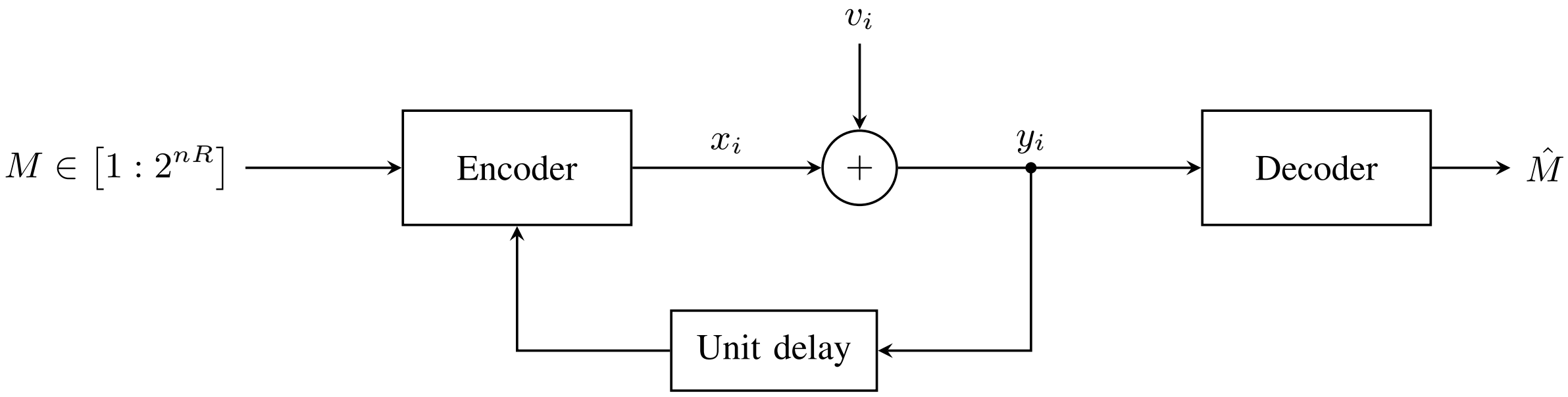

We consider the real additive channel 
\begin{align} 
    y_i = x_i + v_i, \label{eq:channel_def_single}
\end{align}
where $x_i\in \mathbb{R}$ is the channel input, $v_i\in\mathbb{R}$ is the channel noise and $y_i \in \mathbb{R}$ is the channel output. 
The point-to-point setup with feedback is illustrated in Fig.~\ref{fig:feedback_channel}: an encoder aims to transmit a uniform message $M$ over the channel to the decoder, while its inputs can depend on past channel outputs via feedback. 

We follow the standard definitions of feedback codes: for a blocklength of size $n$ and a uniform message over $\MM=\{1,\dots,2^{nR}\}$\footnote{For the scheme construction, the number of messages is rounded down to the nearest multiple of $2K$, where $K$ is a constant defined in Section~\ref{sec:signed-sk}. This rounding does not affect the asymptotic rate.}, a code consists of encoding functions $f_i:\MM\times\mathbb{R}^{i-1}\to\mathbb{R}$, such that the channel input $x_i=f_i(m,y^{i-1})$ depends on the message and past channel outputs, and a decoding function $\varphi:\mathbb{R}^n\to\MM$ such that $\hat M=\varphi(y^n)$ is the decoder's estimate for the message. 

In the case where the noise sequence $v^n:= (v_1,\dots,v_n)$ is independent and identically distributed with a Gaussian distribution $\mathcal{N}(0,V)$, the channel is the classical additive white Gaussian noise (AWGN) channel. In this case, feedback does not increase the channel capacity~\cite{kadota-zakai-ziv1971}, as is true for any memoryless channel~\cite{shannon}. However, the presence of feedback allows the construction of simple coding schemes such as the Schalkwijk-Kailath (SK) coding scheme that achieves the capacity of the AWGN channel with a doubly exponential error probability~\cite{schalkwijk-kailath1966,schalkwijk1966}. In this paper, we focus on deterministic noise without statistical properties. Motivated by the simple SK scheme for the AWGN channel, we ask what the feedback capacity is, whether feedback increases the non-feedback capacity, and mainly if feedback allows one to develop simple capacity-achieving coding schemes when the noise is deterministic.

The noise model in the additive channel~\eqref{eq:channel_def_single} can be described through statistical assumptions, deterministic
constraints, or their combination. Gaussian channels have been
studied extensively both without feedback~\cite{shannon1949, kadota-zakai-ziv1971,
telatar1999} and with feedback~\cite{ebert1970,cover-pombra1989,
kim2010feedback,sabag-kostina-hassibi2023}. Gaussian arbitrarily
varying channels combine Gaussian noise with arbitrary interference
subject to a power constraint as studied in~\cite{hughes-narayan1987,
hughes-narayan1988,csiszar-narayan1991,sarwate-gastpar2012,
hosseinigoki-kosut2019,pereg-steinberg2020}.
Another approach considers communication over individual
sequences without statistical assumptions, where the transmission
rate may depend on the observed channel behavior~\cite{shayevitz-feder2009,
lomnitz-feder2011,lomnitz-feder2013}. In this setting, an analogue
of Fano's inequality and a corresponding channel coding converse
for block finite-state decoders were recently established
in~\cite{merhav2026fano}.
In this paper, we consider deterministic noise subject only
to a power constraint.

\subsection{Deterministic noise}
We consider deterministic noise $v_i\in \mathbb R$, without any statistical properties, that only satisfies the power constraint 
\begin{align} \label{eq:noise_bound}
    \frac1n \sum_{i=1}^n v_i^2\leq V
\end{align}
for some $V>0$. The noise sequence may depend on the codebook but not on the message (this characteristic is sometimes called oblivious noise in the literature). The main challenges with respect to the AWGN are that the noise sequence can be aligned to a single direction, or be concentrated at a single time instant.

The encoder is subject to the power constraint
\begin{gather} \label{eq:power_constraint}
    \sup_{\frac 1 n\norm{\vv}^2\leq V}\mathbb{E}_{M}\left[\frac 1 n \sum_{i=1}^{n} X_i^2\right]\leq P, 
\end{gather}
for $P>0$. That is, it should satisfy the power constraint for any noise sequence averaged over messages.

A \emph{code} consists of encoding functions $\{f_i\}_{i=1}^n$ satisfying \eqref{eq:power_constraint} and the decoding function $\varphi$. No randomness of any type is assumed to be available at the encoder or the decoder. A rate $R$ is achievable if there exists a sequence of codes such that 
\begin{align} \label{eq:worst_case_error_ratio}
    \varepsilon_n:= \sup_{\frac 1 n\norm{\vv}^2\leq V}\Pr_{M}\left(\hat M\neq M\right)\to 0.
\end{align}
That is, the error probability should vanish for any admissible noise sequence.
The feedback capacity $C_{\mathtt{FB}}$ is defined as the supremum of all achievable rates. 

\subsection{Related Work}
Our channel can be viewed as an additive arbitrarily varying
channel (AVC) with noiseless feedback, where the noise sequence
serves as the channel state sequence. Since the introduction
of the AVC framework~\cite{blackwell-breiman-thomasian1960},
the capacity and decoding rules of additive AVCs without
feedback~\cite{csiszar-narayan1989} and the capacity of discrete
AVCs with noiseless feedback~\cite{ahlswede1973feedback,
ahlswede-cai2000} have been studied. The role of limited feedback
in achieving empirical capacity has also been investigated
in~\cite{eswaran-etal2010}.

A related line of work on additive AVCs with quadratic power
constraints has explored the role of encoder randomness and
the adversary's knowledge of the transmitted symbols, both
without feedback~\cite{haddadpour-etal2013,li-etal2018,
zhang-etal2022} and with feedback~\cite{joshi-etal2022}.
In the latter setting, the adversary observes the transmitted
symbols, whereas in our setting the adversary knows the code
but chooses the noise sequence independently of the transmitted
message.

In a seminal paper, Csisz\'ar and Narayan~\cite[Theorem~2]{csiszar-narayan1991} characterized the capacity of the channel introduced above, but with a per-message power constraint and without feedback, as follows
\begin{equation}\label{eq:csiszar}
    C_{\mathtt{PM}}=\begin{cases}
        \frac12\log\left(1+\frac PV\right), & P>V,\\
        0, & P\leq V.
    \end{cases}
\end{equation}
The main contribution is the direct: it is shown that there exist $\abs{\MM}$ codewords (one per message) on the surface of the $n$-dimensional ball with radius $\sqrt{nP}$, $\BB_n\left(\sqrt{nP}\right)$, such that the fraction of codewords close to another codeword by an admissible noise tends to zero. The proof relies on a probabilistic analysis of codewords drawn uniformly from the surface of the ball, and does not provide an explicit structure supporting efficient encoding and decoding. The intuition behind the zero-capacity region, $P<V$, is that the noise sequence can mimic a codeword, making it impossible for the decoder to distinguish between the transmitted codeword and the one introduced by the noise.

Recall that in our setup we assume an average power constraint~\eqref{eq:power_constraint}, while \cite{csiszar-narayan1991} assume a per-message power constraint. This distinction slightly changes the non-feedback capacity characterization, giving 
\begin{equation}\label{eq:csiszar_avg}
    C=\begin{cases}
        \frac12\log\left(1+\frac PV\right), & P\geq V,\\
        0, & P< V.
    \end{cases}
\end{equation}
The capacity in \eqref{eq:csiszar_avg} only changes at $P=V$ compared to \eqref{eq:csiszar}. Thus, the input power should be at least as large as the noise power in order to have a positive rate. The proof of~\eqref{eq:csiszar_avg} appears in Appendix~\ref{apx:csiszar_avg}.

Our main research question is whether the presence of feedback may lead to simple coding schemes that achieve the capacity of the channel in the deterministic setup, or even enlarge the capacity. As a first step, the idea of the converse in~\cite{csiszar-narayan1991} can be used for our channel with feedback giving the following bound. 
\begin{proposition} \label{prop:capacity_bound}
    The feedback capacity is bounded by $C_{\mathtt{FB}}\leq \frac 1 2 \log\left(1+\frac PV\right)$ for all $P,V$.
\end{proposition}
This upper bound and the capacity in~\eqref{eq:csiszar_avg} only agree when $P\geq V$. This implies that feedback does not increase the capacity when $P\geq V$, but it may increase the capacity elsewhere. Indeed, the main result of this paper is a simple coding scheme showing that the upper bound in Proposition~\ref{prop:capacity_bound} is tight. The proof of Proposition~\ref{prop:capacity_bound} appears in Appendix~\ref{apx:channel_capacity}.

\subsection{Feedback Schemes} \label{subsec:Feedback_schemes}
The Schalkwijk-Kailath scheme is a capacity-achieving linear coding scheme for the AWGN channel with feedback~\cite{schalkwijk-kailath1966,schalkwijk1966}. The SK scheme can be viewed as two phases. First, the encoder \emph{embeds} all messages in a real interval, e.g. $\left[-\frac12,\frac12\right]$, using equally spaced message points. Then, the encoder at each time transmits a scaled version of the decoder's estimation error:
\begin{equation}\label{eq:sk_estimation_error_intro}
    x_t^{\mathrm{SK}}\propto\hat\theta_{t-1}-\theta,
\end{equation}
where $\theta$ is the message point and $\hat\theta_{t-1}$ is the linear MMSE estimator of $\theta$ given the first $t-1$ channel outputs. This second phase may be viewed as a \emph{refinement} of the decoder's knowledge, and since the linear MMSE is a linear function of the channel outputs, the encoder is linear both in $\theta$ and $y^{t-1}$. Variants and properties of the SK scheme have been studied in~\cite{wyner1968,gallager-nakiboglu2010, fay-sabag2026}, and its posterior matching interpretation in~\cite{shayevitz-feder2011}.

The main difference between the AWGN channel and our channel is the noise characteristics. The noise in the AWGN channel is distributed normally with variance $V$, but here we do not impose any statistical properties on the noise, except for a bound on its sequence's energy. Consequently, the  analysis of the original SK scheme does not directly apply to our channel.

For the individual sequence setup where the noise sequence is deterministic but its power constraint $V$ is unknown, Lomnitz and Feder~\cite{lomnitz-feder2009} suggested multiplying the SK coding rule by a common random sign that is shared by the encoder and the decoder,
\begin{align}
    X_t^{\text{LF}} = D_t\cdot x_t^{\text{SK}}, \qquad D_t\in\{\pm 1\}.
\end{align}
Their scheme does not assume prior knowledge of the noise power. Instead, for any fixed transmission rate $R$, the transmission power adapts to the empirical noise power so that the resulting signal-to-noise ratio asymptotically satisfies the AWGN capacity formula $R=\frac{1}{2}\log(1+\mathrm{SNR})$. In particular, because the noise sequence is independent of the random signs, the noise contribution cannot be accumulated coherently, allowing the scheme to control the expected transmission power. Note that the common randomness for the sign sequence grows with the blocklength $n$. In our model no common randomness is assumed, but their idea provides a useful insight for our construction.

\subsection{Contribution}
In search of a coding scheme that achieves the upper bound in Proposition~\ref{prop:capacity_bound}, the SK scheme mechanism can be viewed as an instance of a general class of encoders. These encoders first embed the messages in some space $\btheta$ in $\mathbb{R}^{d_n}$, and then use linear functions to generate the channel inputs. We allow the embedding dimension $d_n$ to depend on the blocklength as $o(n)$, which generalizes the SK scheme that utilizes $d_n=1$. Formally, the encoder is written as
\begin{align}\label{eq:linear_encoder} 
    \xx(m,\yy) = A\btheta+B\yy,
\end{align}
where $\btheta\in\mathbb{R}^{d_n}$ is the message embedding, $A\in \mathbb{R}^{n\times d_n}$ maps it to the channel input, and $B\in \mathbb{R}^{n\times n}$ is a strictly lower triangular matrix mapping the channel outputs from the feedback link to the input sequence. In \eqref{eq:linear_encoder}, $\xx,\yy$ are column vectors and, since $B$ is strictly lower triangular, the $t$-th channel input only depends on $y^{t-1}$. 

We denote the maximal achievable rate of linear feedback schemes with message embeddings satisfying $d_n=o(n)$ by $C_{\mathtt{FB}}^{\mathtt{LIN}}(P,V)$. The following theorem characterizes this rate; the formal definition and proof are given in Section~\ref{sec:linear-schemes}.
\begin{theorem} \label{thm:rate_bound_in_low_dimension}
The maximal achievable rate for linear encoders \eqref{eq:linear_encoder} with sublinear embedding dimension is
\begin{align} \label{eq:C_lin_equal}
    C_{\mathtt{FB}}^{\mathtt{LIN}}(P,V)= \begin{cases}
    \frac 1 2 \log\left(\frac{P} {V}\right) & P>V, \\ 
    0 & P\leq V.
    \end{cases}
\end{align}
\end{theorem}
Theorem~\ref{thm:rate_bound_in_low_dimension} reveals an inherent limitation of the SK coding rule when the noise is deterministic. In particular, linear encoders with $d_n=o(n)$ cannot achieve the upper bound in Proposition~\ref{prop:capacity_bound}. We also note that for low nonzero signal-to-noise ratio (SNR) the difference between the achievable rate and the upper bound of $\frac12\log\left(1+\frac PV\right)$ from Proposition~\ref{prop:capacity_bound} is significant. For larger SNRs, the difference between the achievable rate with linear schemes and sublinear message embeddings and the capacity bound tends to $0$. The proof of Theorem~\ref{thm:rate_bound_in_low_dimension} appears in Section~\ref{sec:linear-schemes}.

For $P>V$, a simple linear feedback scheme achieves any rate
$R<\frac12\log(P/V)$. Embed the messages as
$\theta_m=(2m-|\MM|)/(2|\MM|)$ and initialize $\hat\theta_0=0$.
For $t=1,\ldots,n$, transmit and update
\begin{align} \label{eq:scheme_lin}
    x_t &= g_t\cdot \left(\theta_m-\hat\theta_{t-1}\right),
    &\hat\theta_t &= \hat\theta_{t-1}+\frac{y_t}{g_t},
    &g_t &= \sqrt{V}\left(\frac{nP}{(n+1)V}\right)^{t/2}.
\end{align}
The decoder selects the message point that is closest to
$\hat\theta_n$, using a fixed rule to break ties.

To achieve the capacity we should either resort to nonlinear processing of the message or the channel outputs, or increase the embedding dimension to be a linear function of $n$. Indeed, the capacity-achieving scheme by Csisz\'ar and Narayan~\cite{csiszar-narayan1991} can be expressed using the linear encoder in~\eqref{eq:linear_encoder} but with linear embedding dimension $d_n=n$ and without feedback ($B=0^{n\times n}$). For $P<V$, whether a linear scheme with embedding dimension $d_n=\Theta(n)$ can achieve a positive rate remains an open question.

In this work, we take the former approach and show that a nonlinear modification to the SK coding rule suffices to achieve the feedback capacity.

\subsubsection{The Signed--SK Scheme}
The Signed--SK coding scheme is a simple scheme that achieves the feedback capacity of the channel, $C_{\mathtt{FB}}=\frac{1}{2}\log\left(1+\frac{P}{V}\right)$. We partition the messages into a constant number of bins, and embed them into the interval $\left[-\frac 12,\frac 12\right]$ according to spacing determined by the bin. Unlike the SK scheme, here the messages are nonuniformly spaced. Each bin $b$ is assigned a sign sequence of length $n$ derived from a Hadamard matrix, $\{d_t(b)\}_{t=1}^{n}$. At time $t$ the encoder multiplies the symbol prescribed by the SK coding rule by the corresponding sign in the sequence assigned to the bin containing the message:
\begin{align}
    x_t= \overbrace{d_t(b)}^{\mathclap{\text{bin-dependent sign}}}
    \cdot x_t^{SK}.
\end{align}
The decoder operates in two stages. Since all messages within a bin share the same sign sequence, the decoder first computes an estimate for each bin under the assumption that the transmitted message belongs to that bin. It then selects a single estimate from among these candidates. The scheme achieves the feedback capacity and, in particular, a positive rate even when $P<V$, where the capacity without feedback is zero. The error probability of the Signed--SK scheme tends to $0$ exponentially in the blocklength.

The key insight behind the Signed--SK scheme is that assigning different sign sequences to different bins ensures that a fixed noise sequence can accumulate coherently in only a small fraction of the bins. Averaging over messages therefore limits the noise contribution to the transmitted power, allowing the scheme to satisfy the average power constraint. Moreover, since the signs depend on the transmitted message through its bin, the resulting encoding rule is nonlinear and thus the scheme does not contradict the results in Theorem~\ref{thm:rate_bound_in_low_dimension}. Writing the scheme in the form of~\eqref{eq:linear_encoder} with $d_n=1$ yields matrices $A,B$ that depend on the transmitted message. By setting the embedding dimension to be the number of bins and assigning each bin a distinct coordinate, the scheme can be represented with a fixed matrix $A$ while only the matrix $B$ depends on the bin of the transmitted message. Thus, allowing only the feedback matrix $B$ to depend on the message suffices to achieve the feedback capacity. 

\subsection{Notation and Paper Organization}
By default, lowercase Latin and Greek letters denote real numbers. We use superscripts to indicate vector dimensions, as in $x^n=(x_1,\ldots,x_n)$. Sets are denoted by calligraphic letters. $\BB_d(r)$ denotes the $d$-dimensional closed ball with radius $r$, and its volume is $\kappa_d r^d$ where $\kappa_d=\pi^{\frac d 2}/\Gamma\left(\frac d 2+1\right)$ and $\Gamma(\,\cdot\,)$ is the gamma function. All logarithms are to base $2$. The indicator function of a set $\mathcal{S}$ is denoted by $\mathds{1}_{\mathcal{S}}(\,\cdot\,)$. We denote by $\lambda_i(U),\sigma_i(U)$ the $i$-th largest eigenvalue and singular value of the matrix $U$, respectively. We denote by $\vold[d]{\,\cdot\,}$ the $d$-dimensional volume of shapes. If the shapes are contained in a $d$-dimensional subspace of a space of higher dimension, we convert them to $\mathbb{R}^d$ using an orthonormal basis and calculate their volume there.

The remainder of the paper is organized as follows: In Section~\ref{sec:signed-sk} we present the capacity-achieving coding scheme, Signed--SK, and Section~\ref{sec:signed-sk-proofs} includes the proof of the correctness of the scheme. In Section~\ref{sec:linear-schemes} we define linear coding schemes in embedded subspaces and prove Theorem~\ref{thm:rate_bound_in_low_dimension}. Conclusions appear in Section~\ref{sec:conclusions}.

\section{The Signed--SK Coding Scheme}\label{sec:signed-sk} 
In this section, we present the Signed--SK coding scheme, which achieves the feedback capacity $C_{\mathtt{FB}}$. At a high level, the messages are first partitioned into a finite number of bins, and each bin is assigned a spacing parameter. Each message is mapped into a point in $\left[-\frac12,\frac12\right]$ according to the bin's spacing parameter. In addition, we construct a sign sequence for each bin based on the Hadamard matrix (Section~\ref{subsec:message-bins}). The encoder uses the sign sequence associated with the bin containing the transmitted message point, as described in Section~\ref{subsec:signed-encoding}. The decoder computes an estimate for each bin and finds the message point in that bin closest to its estimate. Among these candidates, it selects the one closest to its corresponding estimate and returns the associated message (Section~\ref{subsec:decoding}).

\subsection{Parameters}
We choose a communication rate $0<R<C_{\mathtt{FB}}=\frac12\log\left(1+\frac PV\right)$ and $\alpha$, independent of $n$, such that
\begin{equation}\label{eq:alpha_bounds}
    2^R<\alpha<2^{C_{\mathtt{FB}}},
    \qquad
    q:=\alpha^{-2}\in\mathbb{Q},\qquad \beta:=1-\alpha^{-2}.
\end{equation}
Such a choice of $\alpha$ exists because the interval $(2^{-2C_{\mathtt{FB}}},2^{-2R})$ contains rational numbers.
We require $\alpha^{-2}$ to be rational for a technical step in the decoding analysis of the implementation of the Signed--SK scheme presented here.

In addition, we choose a power of two $K\geq2$, independent of $n$, such that
\begin{equation}\label{eq:common_power_condition}
    (\alpha^2-1)V \cdot 
    \frac{1+\alpha^{-K}}{1-\alpha^{-K}}
    <P.
\end{equation}
The parameter $K$ is the number of bins.

\subsection{Message points, bins and sign sequences}
\label{subsec:message-bins}

\begin{figure}[t]
    \centering
    \resizebox{0.88\linewidth}{!}{%
    \begin{tikzpicture}[
        x=11.2cm,
        y=1cm,
        font=\small,
        >=stealth,
        baselineguide/.style={
            draw=black!18,
            line width=0.35pt
        },
        gapline/.style={line width=0.65pt},
        messagelabel/.style={anchor=south,font=\scriptsize,inner sep=0.4pt},
        spacinglabel/.style={
            font=\footnotesize,
            inner sep=1pt
        }
    ]
        \definecolor{binningBlue}{HTML}{0072B2}
        \definecolor{binningOrange}{HTML}{D55E00}
        \definecolor{binningTeal}{HTML}{009E73}

        \begin{scope}
            \node[font=\small\bfseries]
                at (0,5.85) {Prime-based binning};

            \draw[black!35,dashed,line width=0.45pt]
                (0,-0.65)--(0,5.18);
            \draw[baselineguide]
                (-0.5,4.85)--(0.5,4.85);

            \node[anchor=east,align=center,font=\footnotesize]
                at (-0.56,4.85) {Message\\Points};

            \foreach
                \binlabel/\bincolour/\binmarker/\rowpos/\spacing
                in {
                    0/binningBlue/*/3.4/0.1054092553,
                    1/binningOrange/square*/1.85/0.1290994449,
                    2/binningTeal/diamond*/0.3/0.1666666667
                }
            {
                \draw[baselineguide]
                    (-0.5,\rowpos)--(0.5,\rowpos);

                \node[anchor=east,text=\bincolour]
                    at (-0.56,\rowpos)
                    {$\mathcal E_{\binlabel}$};

                \foreach \sgn in {-1,1} {
                    \foreach \j in {1,2,3} {
                        \pgfmathtruncatemacro{\msgindex}{6*(\j-1)+2*\binlabel+1+(1-\sgn)/2}
                        \ifnum\msgindex<5
                            \node[messagelabel,text=\bincolour]
                                at ({\sgn*\j*\spacing},4.94) {$\msgindex$};
                        \fi
                        \ifnum\msgindex>16
                            \node[messagelabel,text=\bincolour]
                                at ({\sgn*\j*\spacing},4.94)
                                {$2^{nR}\ifnum\msgindex=17\hspace{-2pt}-\hspace{-2pt}1\fi$};
                        \fi
                        \draw[
                            color=\bincolour,
                            fill=\bincolour,
                            mark=\binmarker,
                            mark size=2.3pt,
                            only marks
                        ]
                            plot coordinates {
                                ({\sgn*\j*\spacing},\rowpos)
                            };

                        \draw[
                            color=\bincolour,
                            fill=\bincolour,
                            mark=\binmarker,
                            mark size=1.4pt,
                            only marks
                        ]
                            plot coordinates {
                                ({\sgn*\j*\spacing},4.85)
                            };
                    }
                }

                \draw[color=\bincolour,gapline]
                    (-\spacing,{\rowpos+0.35})
                    --(-\spacing,{\rowpos+0.62});
                \draw[color=\bincolour,gapline]
                    (\spacing,{\rowpos+0.35})
                    --(\spacing,{\rowpos+0.62});
                \draw[color=\bincolour,gapline]
                    (-\spacing,{\rowpos+0.56})
                    --(\spacing,{\rowpos+0.56});

                \node[text=\bincolour,spacinglabel]
                    at (0,{\rowpos+0.78})
                    {$2\Delta_{\binlabel}$};

                \draw[color=\bincolour,gapline]
                    ({2*\spacing},{\rowpos-0.08})
                    --({2*\spacing},{\rowpos-0.36});
                \draw[color=\bincolour,gapline]
                    ({3*\spacing},{\rowpos-0.08})
                    --({3*\spacing},{\rowpos-0.36});
                \draw[color=\bincolour,gapline,<->]
                    ({2*\spacing},{\rowpos-0.31})
                    --({3*\spacing},{\rowpos-0.31});

                \node[text=\bincolour,spacinglabel]
                    at ({2.5*\spacing},{\rowpos-0.55})
                    {$\Delta_{\binlabel}$};
            }

            \draw[black!45,->,line width=0.45pt]
                (-0.51,-0.65)--(0.53,-0.65);

            \foreach \endpoint in {-0.5,0,0.5} {
                \draw[black!45,line width=0.45pt]
                    (\endpoint,-0.60)--(\endpoint,-0.70);
                \node[
                    anchor=north,
                    font=\footnotesize,
                    inner sep=1pt
                ]
                    at (\endpoint,-0.74) {$\endpoint$};
            }

        \end{scope}

    \end{tikzpicture}%
    }
\caption{Illustration of the binning with three bins on $[-0.5,0.5]$. The dashed line marks zero. Each bin $\EE_b$, $b=0,1,2$, is symmetric about zero, with spacing $\Delta_b$ between consecutive message points on each side of zero. Colors and markers distinguish the bins. The top row shows all message points, labeled by their original message indices.}    \label{fig:message_bins}
\end{figure}
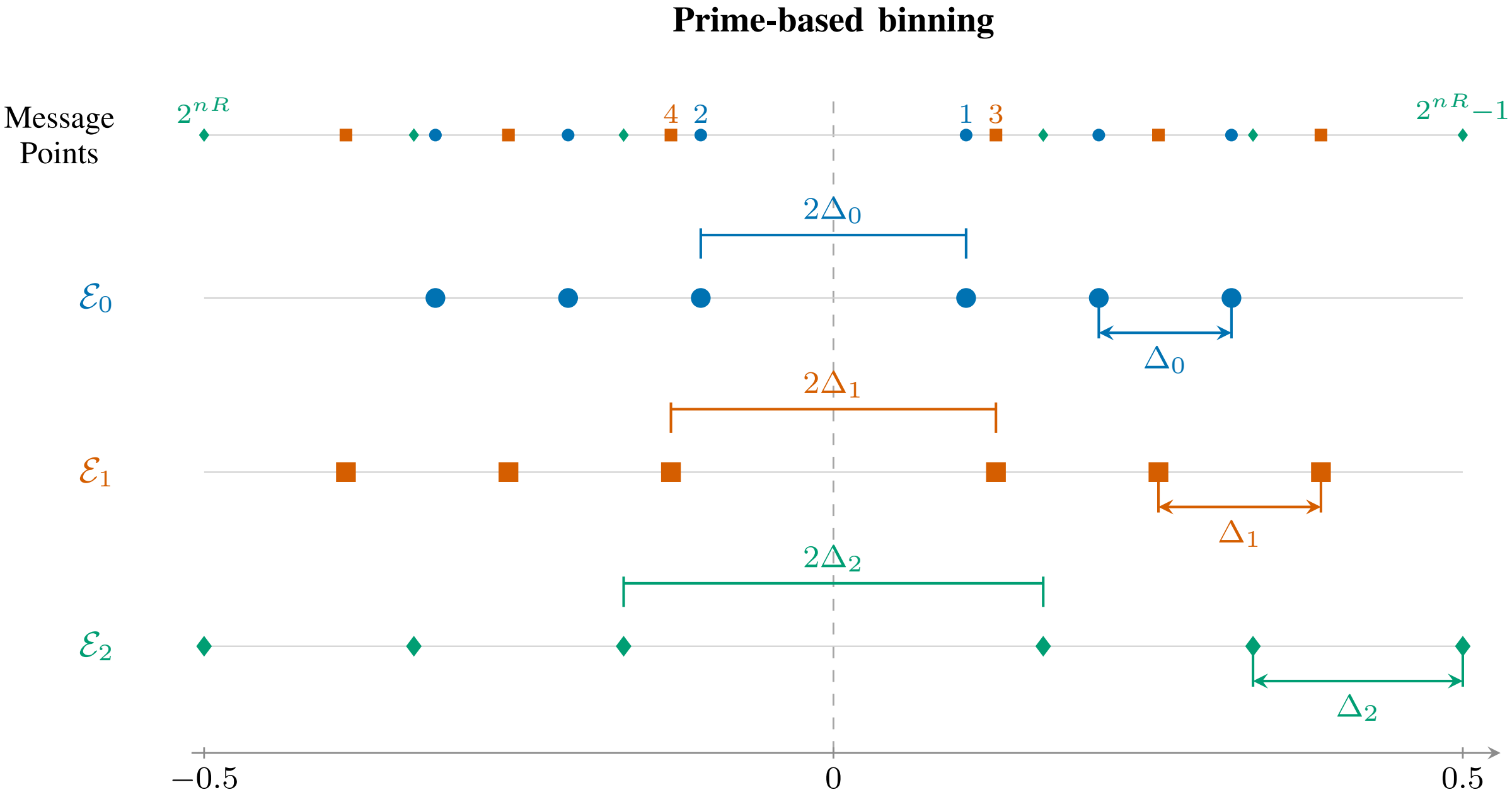

We index the messages by $\MM=[1:\abs{\MM}]$, and assume that $2K$ divides $\abs{\MM}$.
In what follows, we construct the message point of a message $m$, denoted by
$\theta_m\in\left[-\frac12,\frac12\right]$, or $\theta$
for short, and its corresponding bin index is
$b_\theta\in[0:K-1]$.
Figure~\ref{fig:message_bins} illustrates our construction for the message points and their partition into bins.

For each message $m\in\MM$, define its bin index by
\begin{align}\label{eq:unequal_message_in_bin_condition}
    b_m
    =\left\lfloor\frac{m-1}{2}\right\rfloor\bmod K.
\end{align}
Let $p_1=2<\cdots<p_K$ be the first $K$ primes, and
for bin $b$, define its spacing parameter as
\begin{align}\label{eq:unequal_bin_spacing}
    \Delta_b
    :=\frac{\sqrt{p_{b+1}}K}{\sqrt{p_K}\abs{\MM}}.
\end{align}
The message point of a message $m$ belonging to bin $b$ is
\begin{align}\label{eq:unequal_message_def}
    \theta_m
    =(-1)^{m-1}
    \left\lceil\frac{m}{2K}\right\rceil
    \Delta_{b_m}.
\end{align}
Within each bin, consecutive message points on each side
of zero are spaced $\Delta_b$ apart, while the central
gap is $2\Delta_b$. Thus, the resulting bins are
\begin{align}\label{eq:unequal_bin_def}
    \EE_b
    =
    \left\{
        \pm r\Delta_b
        \;\middle|\;
        r=1,\dots,N_n
    \right\},
    \qquad N_n=\frac{\abs{\MM}}{2K}.
\end{align}
The bins are pairwise disjoint because the ratio of the
spacings of two distinct bins is irrational.
The set of all message points is
$\mcalTheta:=\bigcup_{b=0}^{K-1}\EE_b$.

We now assign a sign sequence to each bin.
Let $H_K\in\{\pm1\}^{K\times K}$ be the
Sylvester--Hadamard matrix, defined recursively by
\begin{align}
    H_1=(1),
    \qquad
    H_{2j}=
    \begin{pmatrix}
        H_j&H_j\\
        H_j&-H_j
    \end{pmatrix},
    \qquad j=1,2,4,\ldots.
\end{align}
Then, for each bin $b=0,\ldots,K-1$, define its signs
by periodically repeating row $b+1$:
\begin{align}\label{eq:periodic_hadamard_signs}
    d_t(b)
    =(H_K)_{b+1,\;1+((t-1)\bmod K)},
    \qquad t=1,\ldots,n.
\end{align}

\subsection{Encoding}\label{subsec:signed-encoding}
For every bin index $b$ and time $t=1,\dots,n$,  define the recursive estimate
\begin{align}\label{eq:per_bin_estimation_iter_rule}
    \hat\theta_t(b)
    =
    \hat\theta_{t-1}(b)
    -d_t(b)\cdot \beta\alpha^{-t}y_t,
    \qquad
    \hat\theta_0(b)=0.
\end{align}
The estimate $\hat\theta_{t-1}(b)$ is only based on past channel outputs and thus can be causally computed both at the encoder and the decoder. 

To transmit the message point $\theta\in\EE_{b_\theta}$, the channel input at time $t$ is:
\begin{align}\label{eq:transmit_def}
    x_t = \overbrace{d_t(b_\theta)}
        ^{\mathclap{\text{bin-dependent sign}}}
    \cdot
    \underbrace{
        \alpha^t\left(\hat\theta_{t-1}(b_\theta)-\theta\right)
    }_{\text{SK coding}}.
\end{align}

\subsection{Decoding}\label{subsec:decoding}
Given $\yy$, for each bin $b$, the decoder computes
\begin{align}\label{eq:decoder_estimator_definition}
    \hat\theta(b)
    =\argmin_{\theta'\in\EE_b}
    \abs{\theta'-\frac{\hat\theta_n(b)}{1-\alpha^{-2n}}}.
\end{align}
The decoder then selects
\begin{align} \label{eq:b_hat_def}
    \hat b
    =\argmin_{0\leq b<K}
    \abs{\hat\theta(b)-\frac{\hat\theta_n(b)}{1-\alpha^{-2n}}}
\end{align}
and returns the message corresponding to $\hat\theta(\hat b)$.
Ties are resolved arbitrarily.
\begin{remark}\label{rem:signed-sk-family}
The encoding and decoding rules in~\eqref{eq:transmit_def}-\eqref{eq:b_hat_def} define a family of Signed--SK coding schemes. The choice of these message embeddings and sign sequences will lead to a capacity-achieving construction, but other embeddings, partitions into bins and sign sequences may achieve the capacity as well.
\end{remark}

\begin{theorem}\label{thm:correctness_rate_and_power}
    The Signed--SK scheme achieves any rate $R<\frac 12\log \left(1+\frac PV\right)$. In particular, it satisfies the power constraint and its error probability decays exponentially with blocklength.
    
    Together with Proposition~\ref{prop:capacity_bound}, the feedback capacity is $C_{\mathtt{FB}}=\frac 12\log \left(1+\frac PV\right)$ for all $P,V$.
\end{theorem}

We note that the Signed--SK scheme is composed of $K$ linear coding schemes, each corresponding to a different bin. Thus, it can be viewed as a part of a family of coding schemes that first, according to the message, pick a linear coding scheme, and then transmit using that scheme. Combined with Theorem~\ref{thm:rate_bound_in_low_dimension}, this shows that while a single linear coding scheme with embedding dimension $d_n=o(n)$ cannot achieve capacity, every rate $R<C_{\mathtt{FB}}$ can be achieved by message-dependent selection among finitely many such schemes, where their number $K$ is independent of $n$.

\section{Proof of Theorem~\ref{thm:correctness_rate_and_power}}\label{sec:signed-sk-proofs}
Following Remark~\ref{rem:signed-sk-family} on our specific choice of bins, message points, and sign sequences, we first present two conditions that are sufficient for a Signed--SK scheme to achieve the capacity in Theorem~\ref{thm:correctness_rate_and_power}.

\subsection{Conditions on the sign sequences and bin spacings}
For a pair of bins $b,b'$, define the weighted correlation between their sign sequences by
\begin{align}\label{eq:gamma_def}
    \gamma_{b,b'}
    =
    \frac{\beta}{1-\alpha^{-2n}}
    \sum_{t=1}^{n}
    \alpha^{-2(t-1)}d_t(b)d_t(b').
\end{align}
We require the following conditions to hold for all sufficiently
large $n$. 
\paragraph{Orthogonality}
\begin{align}
    \frac 1 K\sum_{b=0}^{K-1}d_{k}(b)d_{k'}(b)=\mathds{1}\{k\equiv k' \pmod K\},
    \quad \text{for all } 1\leq k,k'\leq n.
    \tag{C1}\label{eq:sign_orthogonality}
\end{align}

\paragraph{Separation}
For some constants $\mu>0$ and $1<\delta<\alpha/2^R$, both independent of $n$, and for all sufficiently large $n$:
\begin{align}
    \min_{b'\neq b}\ \min_{\substack{h\in\mathbb Z\\1\leq h\leq\delta^n}}
    h\left\|
        h\,\gamma_{b,b'}\frac{\Delta_b}{\Delta_{b'}}
    \right\|_{\mathbb Z}
    \geq \mu,
    \tag{C2}\label{eq:sign_separation}
\end{align}
where $\|x\|_{\mathbb Z} := \min_{k\in\mathbb Z}|x-k|$.

Equivalently, condition~\eqref{eq:sign_separation} can be written as
\begin{equation}\label{eq:sign_separation_rational}
    \forall\, b\neq b',\quad
    h\in\{1,\ldots,\lfloor\delta^n\rfloor\},\quad
    \chi \in\mathbb Z:\quad
    \left|\gamma_{b,b'}\frac{\Delta_b}{\Delta_{b'}}-\frac{\chi}{h}\right|
    \geq\frac{\mu}{h^2}.
\end{equation}
This condition is similar to the definition of badly approximable numbers~\cite{schmidt1966}: a real number $x$ is badly approximable if there exists a constant $c>0$ such that $|x-\chi/h|\geq c/h^2$ for all $\chi\in\mathbb Z$ and integers $h\geq1$. Here, the denominator $h$ is restricted to $h\leq\delta^n$. A single constant $\mu$ should apply for all sufficiently
large $n$, although $\gamma_{b,b'}$ depends on $n$.

The following theorem states that the binning and sign sequences satisfy these conditions.
\begin{theorem}\label{thm:prime_sign_conditions}
    The binning~\eqref{eq:unequal_bin_def} and the sign sequences~\eqref{eq:periodic_hadamard_signs}
    satisfy~\eqref{eq:sign_orthogonality}
    and~\eqref{eq:sign_separation}
    for all sufficiently large $n$.
\end{theorem}

The proof of Theorem~\ref{thm:prime_sign_conditions} is presented in Section~\ref{subsec:proof-prime-signs}. We next prove Theorem~\ref{thm:correctness_rate_and_power} using the result of Theorem~\ref{thm:prime_sign_conditions}. 

\subsection{Proof of Theorem~\ref{thm:correctness_rate_and_power}}
The proof consists of two parts. We first show that the error probability tends to zero and then establish that the scheme satisfies the power constraint. We begin with three lemmas which will be useful for the proof. The proofs of these lemmas can be found in Section~\ref{subsec:proofs_of_lemmas_for_thm_2}.

The first lemma characterizes the transmitted symbols and the decoder’s estimates.
\begin{lemma} \label{lem:msg_estimator_linear}
Let $y^n$ be the channel outputs resulting from a message point $\theta\in\EE_{b}$ and some admissible noise sequence $\vv$. Then the transmitted symbol at time $t$ can be written as:
\begin{align} \label{eq:transmit_value}
     x_t(\theta,\vv)= - d_t(b)\cdot \left(\alpha^{-(t-2)}\cdot \theta + \beta\cdot \sum_{k=1}^{t-1} \alpha^{-t+2+k} d_k(b)v_{k} \right).
\end{align}
In addition, for every bin $\EE_{b'}$, the estimator can be written as
\begin{align} \label{eq:z_linear}
    \frac{\hat\theta_n(b')}{1-\alpha^{-2n}}= \gamma_{b,b'}\cdot\theta + \psi_{b,b'}(\vv),
\end{align}
where $\gamma_{b,b'}$ is defined in~\eqref{eq:gamma_def} and
\begin{align}\label{eq:lambda_def}
    \psi_{b,b'}(\vv)=\frac{\beta}{1-\alpha^{-2n}}\sum_{t=1}^{n}\left[-d_t(b')+\beta d_t(b)\sum_{k=1}^{n-t}\alpha^{-2(k-1)}d_{t+k}(b)d_{t+k}(b')\right]\alpha^{-t}v_t.
\end{align}
\end{lemma}
We note that both $\gamma_{b,b'}$ and $\psi_{b,b'}(v^n)$ depend only on the bins and the noise sequence, and not on the specific message that was transmitted.

We proceed to analyze the error probability. The decoding algorithm in Section~\ref{subsec:decoding} implies that errors may occur in two different scenarios. The following two lemmas analyze these steps and show that the probability of encountering an error in them tends to $0$.
\begin{lemma} \label{lem:same_bin_confusability}
    Let 
    \begin{align} \label{eq:E_1_def}
        E_1(\theta,\vv) = \left\{\exists \theta'\in\EE_{b_{\theta}}\setminus\{\theta\} \where \abs{\theta' - \frac{\hat\theta_n(b_\theta)}{1-\alpha^{-2n}}}\leq \abs{\theta - \frac{\hat\theta_n(b_\theta)}{1-\alpha^{-2n}}}\right\}.
    \end{align}
    Then it holds for sufficiently large $n$ that
    \begin{align}
        \sup_{\frac{1}{n}\norm{\vv}^2\leq V}\Pr_\Theta[E_1(\Theta,\vv)] = 0,
    \end{align}
    where $\Theta$ is uniformly distributed on $\mcalTheta$.
\end{lemma}
In words, $E_1$ is the event where there exists another message from the bin of the transmitted message that is at least as close to the corresponding estimator as the transmitted message.

\begin{lemma} \label{lem:different_bin_confusability_theoretical}
    Assume that condition~\eqref{eq:sign_separation} is satisfied for all sufficiently large $n$. Let
    \begin{align}
        E_2(\theta,\vv) = \left\{\hat b \neq b_\theta \right\},
    \end{align}
    where $\hat b$ is defined in~\eqref{eq:b_hat_def}. Then,
    \begin{align}
        \sup_{\frac{1}{n}\norm{\vv}^2\leq V}\Pr_\Theta[E_2(\Theta,\vv)] \to 0,
    \end{align}
    with exponential convergence, where $\Theta$ is uniformly distributed on $\mcalTheta$.
\end{lemma}
In words, the event $E_2$ can occur only if there exists another pair of message and estimator corresponding to a different bin that are at least as close to one another as the correct pair.

Equipped with these lemmas we can turn to proving the theorem.
\begin{proof} [Proof of Theorem~\ref{thm:correctness_rate_and_power}]
Let $\Theta$ be distributed uniformly on $\mcalTheta$. First, we need to prove that the error probability tends to $0$. The decoding failure event is a subset of $E_1\cup E_2$ and thus:
\begin{align}
    \varepsilon_n&\leq \sup_{\frac 1 n\norm{\vv}^2\leq V}\Pr_\Theta(E_1\cup E_2) \nonumber \\
    &\overset{(a)}\leq \sup_{\frac 1 n\norm{\vv}^2\leq V}\Pr_\Theta[E_1]+\sup_{\frac 1 n\norm{\vv}^2\leq V}\Pr_\Theta[E_2] \nonumber \\
    &\overset{(b)} \to 0,
\end{align}
with exponential convergence. Step $(a)$ follows from the union bound and $(b)$ follows from Lemmas~\ref{lem:same_bin_confusability} and~\ref{lem:different_bin_confusability_theoretical}.

Now we turn to proving that the scheme satisfies the power constraint in~\eqref{eq:power_constraint}. Let $\vv$ be fixed noise. Calculating the power at a specific time $t$ gives:
\begin{align}
    \expect_\Theta \left[X_t(\Theta,\vv)^2\right] &\overset{(a)}= \alpha^{-2(t-2)}\cdot \expect_\Theta\left[\Theta^2\right] + 2\alpha^{-(t-2)}\beta\cdot\sum_{k=1}^{t-1} \expect_\Theta \left[\alpha^{-t+2+k} v_{k} d_k(b_\Theta)\cdot \Theta\right] \nonumber \\
    &\quad + \beta^2\cdot \expect_\Theta\left[\left(\sum_{k=1}^{t-1} \left(\alpha^{-t+2+k} d_k(b_\Theta)\cdot v_{k}\right)\right)^2\right] \nonumber \\
    \label{eq:power_expanded2} &\overset{(b)}\leq \frac{\alpha^{-2(t-2)}}{4} + \beta^2\cdot \sum_{\substack{1\leq k,k'\leq t-1\\ k\equiv k'\pmod K}}\alpha^{4-2t+k+k'}|v_kv_{k'}|,
\end{align}
where $(a)$ follows from the expression for the transmitted symbol in Lemma~\ref{lem:msg_estimator_linear} and $(b)$ follows from $\expect_\Theta[\Theta^2]\leq\frac 1 4$, the fact that the bins are symmetric and of the same size, which implies $\expect_\Theta[\Theta\,d_k(b_\Theta)]=0$, and~\eqref{eq:sign_orthogonality} which gives $\left|\expect_\Theta[d_k(b_\Theta)d_{k'}(b_\Theta)]\right|=\mathds{1}\{k\equiv k'\pmod K\}$.

Taking the average power across all transmissions then gives:
\begin{align}
    \frac1n\expect_\Theta\left[
        \sum_{t=1}^{n}X_t(\Theta,\vv)^2
    \right]
    &\overset{(a)}\leq
    \frac{\alpha^2}{4\beta n}
    +
    \frac{\beta\alpha^2}{n}
    \sum_{\substack{1\leq k,k'\leq n-1 \\
                    k\equiv k'\pmod K}}
    \alpha^{-|k-k'|}|v_kv_{k'}| \nonumber \\
    &\overset{(b)}\leq \frac{\alpha^2}{4\beta n}
    +
    \frac{\beta\alpha^2}{n} \cdot  \sum_{k=1}^{n-1}v_k^2
    \sum_{\substack{1\leq k'\leq n-1\\
                    k'\equiv k\pmod K}}
    \alpha^{-|k-k'|} \nonumber\\
    &\overset{(c)}
    \leq \frac{\alpha^2}{4\beta n}
    +
    \frac{\beta\alpha^2}{n} \left(
        1+2\sum_{r=1}^{\infty}\alpha^{-rK}
    \right)\norm{\vv}^2 \nonumber \\
    &\overset{(d)}\leq  \frac{\alpha^2}{4\beta n}
    +
    \frac{1+\alpha^{-K}}{1-\alpha^{-K}}\cdot \beta\alpha^2V,
\end{align}
where $(a)$ follows from~\eqref{eq:power_expanded2}, evaluating the geometric series, changing the order of summation and using
\begin{align}
    \sum_{t=\max\{k,k'\}+1}^{n}
    \alpha^{4-2t+k+k'}
    \leq
    \frac{\alpha^2}{\beta}\cdot \alpha^{-|k-k'|},
\end{align}
$(b)$ follows from $2\abs{v_kv_{k'}}\leq v_k^2+v_{k'}^2$. Inequality~$(c)$ follows from extending the inner sum to all integers $k'$ satisfying $k'\equiv k\pmod K$, and $(d)$ follows from evaluating the geometric series and using the power constraint on the admissible noise sequence.

Since $\beta\alpha^2=\alpha^2-1$,
\eqref{eq:common_power_condition} implies that this bound
is at most $P$ for all sufficiently large $n$,
uniformly over admissible $\vv$.
\end{proof}

\begin{remark}
The main role of the signs is to control the average transmitted power, rather than to improve the error probability. As can be seen from step $(a)$ of~\eqref{eq:power_expanded2}, if we set $d_t(b)=1$ for every bin and time $b,t$, the contributions of noises of the same sign accumulate coherently, thus increasing the noise contribution to the average power. By allowing the signs to depend on the bin, these contributions may accumulate coherently in some bins but cancel in others. This controls the worst-case average power and allows the scheme to satisfy the power constraint at the desired rate.
\end{remark}

As mentioned earlier, the Signed--SK scheme consists of $K$ linear coding schemes, one of which is selected according to the transmitted message. Consider each of these schemes separately, with its corresponding bin as the message set. The proof shows that each scheme achieves zero error for any admissible noise sequence. However, the average power constraint is guaranteed to hold only when averaging across all schemes, and not necessarily for each scheme individually.

\subsection{Proofs of Lemmas for Theorem~\ref{thm:correctness_rate_and_power}} \label{subsec:proofs_of_lemmas_for_thm_2}
\begin{proof} [Proof of Lemma~\ref{lem:msg_estimator_linear}]
    Let $\theta\in\EE_{b}$ be the encoded message. We begin by calculating the transmitted value $x_t(\theta,\vv)$ at each time $t$. By the transmission rule~\eqref{eq:transmit_def}, 
    \begin{align}
        \hat\theta_{t}(b)-\theta &\overset{(a)}= \hat\theta_{t-1}(b)-\beta\alpha^{-t}d_{t}(b)\cdot (x_{t}+v_{t})-\theta \nonumber\\
        &\overset{(b)}= \alpha^{-2}\left(\hat\theta_{t-1}(b)-\theta\right)  -\beta\alpha^{-t}d_{t}(b)\cdot v_{t},
    \end{align}
    where in $(a)$ we used~\eqref{eq:per_bin_estimation_iter_rule} and the channel rule~\eqref{eq:channel_def_single}, and in $(b)$ we used the transmission rule~\eqref{eq:transmit_def}. Iterating this recurrence from the initial condition $\hat\theta_0(b)=0$ gives:
    \begin{align}
         \hat\theta_{t}(b) - \theta &= -\alpha^{-2t} \theta-\beta\cdot \sum_{k=1}^{t} \alpha^{-2t+k} d_k(b) v_{k}
    \end{align}
    Substituting this back into~\eqref{eq:transmit_def} gives~\eqref{eq:transmit_value}, as required.

    Next, using the definition in~\eqref{eq:per_bin_estimation_iter_rule}, we derive the linear form of the estimator:
    \begin{align}
        \frac{\hat\theta_n(b')}{1-\alpha^{-2n}}&=\frac{1}{1-\alpha^{-2n}} \sum_{t=1}^{n} \bigl(\hat\theta_t(b')-\hat\theta_{t-1}(b')\bigr) \nonumber\\
        &=-\frac{\beta}{1-\alpha^{-2n}}\sum_{t=1}^{n}\alpha^{-t}d_t(b')y_t,
    \end{align}
    where the first equality follows by telescoping with $\hat\theta_0(b')=0$.
    
    Substituting~\eqref{eq:channel_def_single} and~\eqref{eq:transmit_value} into the last expression yields
    \begin{align}
        \frac{\hat\theta_n(b')}{1-\alpha^{-2n}} &= \frac{\beta}{1-\alpha^{-2n}}
        \sum_{t=1}^{n}\alpha^{-2t+2}d_t(b)d_t(b') \cdot\theta \nonumber \\
        &\quad+\frac{\beta^2}{1-\alpha^{-2n}} \sum_{t=1}^n \sum_{k=1}^{t-1} \alpha^{-2t+2+k} d_t(b)d_t(b')d_k(b)v_k - \frac{\beta}{1-\alpha^{-2n}} \sum_{k=1}^{n}\alpha^{-k}d_k(b')v_k.
    \end{align}
    The coefficient of $\theta$ is $\gamma_{b,b'}$, as defined in~\eqref{eq:gamma_def}, and collecting the coefficient of each $v_k$ in the remaining terms gives $\psi_{b,b'}(\vv)$, as defined in~\eqref{eq:lambda_def}.
\end{proof}

\begin{proof} [Proof of Lemma~\ref{lem:same_bin_confusability}]
    The distance between the transmitted message point and its bin's estimator can be bounded by
    \begin{align}
        \abs{\theta - \frac{\hat\theta_n(b)}{1-\alpha^{-2n}}}&\overset{(a)}= \abs{(1-\gamma_{b,b})\cdot \theta - \psi_{b,b}(\vv)} \nonumber\\
        &\overset{(b)}=\abs{\psi_{b,b}(\vv)}\nonumber \\
        &\overset{(c)}=\frac{\beta}{1-\alpha^{-2n}}\cdot\abs{\sum_{t=1}^{n}d_t(b)\alpha^{-2n+t}v_t}\nonumber \\
        &\overset{(d)}\leq \frac{\beta}{1-\alpha^{-2n}}\cdot \sqrt{\sum_{t =1}^{n} (d_t(b)\alpha^{-2n+t})^2}\cdot \sqrt{\sum_{t=1}^n v_t^2} \nonumber\\
        \label{eq:deviation_bound} &\stackrel{(e)}\leq\alpha^{-n} \cdot \sqrt{\frac{\beta nV}{1-\alpha^{-2n}}},
    \end{align}
    where $(a)$ follows from \eqref{eq:z_linear}, and $(b)$ follows from \eqref{eq:gamma_def} and $\gamma_{b,b}=1$. For $(c)$, setting $b'=b$ in~\eqref{eq:lambda_def} and using $d_{t+k}(b)^2=1$ gives the geometric sum $\beta\sum_{k=1}^{n-t}\alpha^{-2(k-1)}=1-\alpha^{-2(n-t)}$ which simplifies the expression. Step $(d)$ is the Cauchy--Schwarz inequality. Finally, $(e)$ follows by evaluating the sum and using $d_t(b)^2=1$ and $\sum_{t=1}^n v_t^2\leq nV$. We denote this bound by $\rho_n :=  \alpha^{-n} \cdot \sqrt{\frac{\beta nV}{1-\alpha^{-2n}}}$.

    Since $\alpha>2^R$, 
    \begin{align}
        \abs{\MM}\rho_n = O\left(\sqrt{n}\left(\frac{2^R}\alpha\right)^n\right)\to0.
    \end{align}
    Hence, we have that for sufficiently large $n$:
    \begin{align}
        \abs{\theta-\frac{\hat\theta_n(b)}{1-\alpha^{-2n}}}\leq\rho_n= o\left(\frac{1}{\abs{\MM}}\right).
    \end{align}
    By the binning, every
    $\theta'\in\EE_b\setminus\{\theta\}$ satisfies
    \begin{align}
        \abs{\theta'-\theta}
        \geq \Delta_b
        \geq \frac{K}{\sqrt{p_K}\abs{\MM}}
        \overset{(\ast)}>2\rho_n,
    \end{align}

    where the inequality marked by $(\ast)$ is true for sufficiently large $n$. Thus, $\theta$ is the unique nearest message point in its bin. Since this holds for all messages and admissible noise vectors, we get that $E_1$ is impossible for all sufficiently large $n$.
\end{proof}

\begin{proof}[Proof of Lemma~\ref{lem:different_bin_confusability_theoretical}]
    Fix an admissible noise vector $\vv$.
    Let $\EE_b$ be the bin from which a message is transmitted
    and let $\EE_{b'}$, with $b'\neq b$, be a competing bin.
    Fix the signs of the messages
    $s,s'\in\{\pm1\}$.
    The message points can be expressed as
    \begin{align} \label{eq:message_representation}
        \theta
        &=s r\Delta_b,
        \qquad
        \theta'
        =s' r'\Delta_{b'},
    \end{align}
    where
    $\Delta_b$ and $\Delta_{b'}$ are the
    corresponding within-side spacings, and
    $r,r'\in\left\{1,\ldots,N_n\right\}$
    index the magnitudes within their corresponding bins.

    Any candidate witnessing $E_2(\theta,\vv)$ satisfies
    $\abs{\theta'-\frac{\hat\theta_n(b')}{1-\alpha^{-2n}}}
    \leq \abs{\theta-\frac{\hat\theta_n(b)}{1-\alpha^{-2n}}}\leq\rho_n$
    by~\eqref{eq:deviation_bound}.
    For an upper bound, we may count all points in the
    competing bin whose residual is at most $\rho_n$.

    Using~\eqref{eq:z_linear}, we obtain
    \begin{align}
        \abs{\theta'-\frac{\hat\theta_n(b')}{1-\alpha^{-2n}}}
        =
        \abs{\theta'-\gamma_{b,b'}\theta
                    -\psi_{b,b'}(\vv)}.
    \end{align}
    
    Define
    \begin{align}
        \widetilde\gamma_{b,b'}
         := 
        \gamma_{b,b'}\frac{\Delta_b}{\Delta_{b'}}.
    \end{align}
    
    Substituting~\eqref{eq:message_representation},
    multiplying the expression inside the absolute value
    by $s$, and dividing by
    $\Delta_{b'}$, we obtain
    \begin{align} \label{eq:z_norm_cond_inter_confus}
        \znorm{
            \widetilde\gamma_{b,b'}r+\eta
        }
        &\leq
        \abs{
            \widetilde\gamma_{b,b'}r
            +\eta-ss'r'
        }
        \leq
        \frac{\rho_n}{\Delta_{b'}}.
    \end{align}
    The first inequality holds because the distance to the
    nearest integer is at most the distance to the integer
    $ss'r'$.
    Here $\eta=s\psi_{b,b'}(\vv)/\Delta_{b'}$. The shift $\eta$ depends only on the bins, signs, and
    noise, and is independent of $r,r'$.
    
    Let $1<\delta<\alpha/2^R$ be the constant from the separation condition and denote $\ell_n=\lfloor\delta^n\rfloor$. Since $b\neq b'$,
    \eqref{eq:sign_separation}
    gives, for all sufficiently large $n$ and for every $h=1,\ldots,\ell_n$,
    \begin{align} \label{eq:proof_DIO}
        h\znorm{
            h\widetilde\gamma_{b,b'}
        }
        \geq\mu.
    \end{align}

    Partition
    $\left\{1,\ldots,N_n\right\}$
    into consecutive blocks of $\ell_n+1$ indices, except possibly the last.
    For distinct indices $r_1,r_2$ in the same block,
    $1\leq|r_1-r_2|\leq \ell_n$.
    Applying~\eqref{eq:proof_DIO} therefore yields
    \begin{align}
        \znorm{
            \widetilde\gamma_{b,b'}(r_1-r_2)
        }
        \geq
        \frac{\mu}{|r_1-r_2|}
        \geq
        \frac{\mu}{\ell_n}.
    \end{align}
    If both indices satisfy~\eqref{eq:z_norm_cond_inter_confus},
    the triangle inequality instead gives
    \begin{align}
        \znorm{
            \widetilde\gamma_{b,b'}(r_1-r_2)
        }
        &\leq
        \znorm{
            \widetilde\gamma_{b,b'}r_1+\eta
        }
        +
        \znorm{
            \widetilde\gamma_{b,b'}r_2+\eta
        } \nonumber\\
        &\leq
        \frac{2\rho_n}{\Delta_{b'}}.
    \end{align}
    These bounds contradict one another for sufficiently
    large $n$, because
    
    \begin{align}
        \frac{2\rho_n\ell_n}{\Delta_{b'}\mu}
        &=O\left(\rho_n\abs{\MM}\delta^n\right) \nonumber\\
        &=O\left(
            n^{1/2}
            \left(\frac{2^R\delta}{\alpha}\right)^n
        \right)
        \longrightarrow0,
    \end{align}
    where we used
    $\Delta_{b'}=\Theta\left(1/\abs{\MM}\right)$,
    the bound~\eqref{eq:deviation_bound},
    and $2^R\delta<\alpha$.
    Hence each block contains at most one qualifying
    index $r$. 

    There are
    $\left\lceil
        \frac{N_n}{\ell_n+1}
    \right\rceil$
    blocks and $\frac{\abs{\MM}}{K}$ messages in each bin.
    Conditioning on the true bin
    $b_\Theta=b$,
    we take a union bound over the sign $s$ and
    the $K-1$ competing bins to obtain
    \begin{align}
        \Pr_\Theta\left[
            E_2(\Theta,\vv)
            \,\middle|\,b_\Theta=b
        \right]
        &\leq
        2(K-1)\frac{K}{\abs{\MM}}
        \left\lceil
            \frac{N_n}{\ell_n+1}
        \right\rceil \nonumber\\
        &\leq
        2(K-1)
        \left(
            \frac{1}{2(\ell_n+1)}
            +\frac{K}{\abs{\MM}}
        \right) \nonumber\\
        &=O\left(\delta^{-n}+2^{-nR}\right) \nonumber\\
        &\to 0.
    \end{align}
    
    The bound is independent of $b$, so averaging over
    the true bin gives the same bound on
    $\Pr_\Theta[E_2(\Theta,\vv)]$.
    
    The bound is uniform over admissible $\vv$,
    proving the claim.
\end{proof}

By the proof of Lemma~\ref{lem:different_bin_confusability_theoretical} and the proof of Theorem~\ref{thm:correctness_rate_and_power}, the error probability tends to zero exponentially as $O\left(\delta^{-n}+2^{-nR}\right)$ where $1<\delta<\alpha / 2^R$ and $\alpha<2^{C_{\mathtt{FB}}}$ are the parameters used in the coding scheme. Taking $\alpha$ and $\delta$ arbitrarily close to their upper bounds increases the number of bins $K$ (through~\eqref{eq:common_power_condition}), but gives an error exponent arbitrarily close to $\min\{C_{\mathtt{FB}} - R, R\}$. In the original SK scheme, the error tends to zero doubly exponentially.

\subsection{Proof of Theorem~\ref{thm:prime_sign_conditions}}\label{subsec:proof-prime-signs}
\begin{proof}[Proof of Theorem~\ref{thm:prime_sign_conditions}]
Column orthogonality of the Hadamard matrix $H_K$ immediately gives~\eqref{eq:sign_orthogonality}.

To prove~\eqref{eq:sign_separation}, fix distinct bins $b,b'$.
The product of their signs $d_t(b)d_t(b')$ is $K$-periodic.
Define
\begin{align}
    \overline\gamma_{b,b'}
    & := 
    (1-q)\sum_{t=1}^{\infty}
    q^{t-1}d_t(b)d_t(b') \nonumber\\
    \label{eq:prime_gamma_limit} &=
    \frac{1-q}{1-q^K}
    \sum_{t=1}^{K}q^{t-1}d_t(b)d_t(b').
\end{align}
This is a nonzero rational number.
Indeed, the polynomial in the numerator has integer coefficients
and leading coefficient $\pm1$, so its rational roots must be
integers; hence it cannot vanish at the chosen rational $q\in(0,1)$ in~\eqref{eq:alpha_bounds}.

From the binning, $\Delta_b / \Delta_{b'}=\sqrt{p_{b+1}/p_{b'+1}},$ and because $p_{b+1},p_{b'+1}$ are different prime numbers, $\xi_{b,b'}:= \overline\gamma_{b,b'} \sqrt{p_{b+1}/p_{b'+1}}$ is a quadratic irrational.

We next obtain a lower bound on $h\|h\xi_{b,b'}\|_{\mathbb Z}$ that is independent of $n$.
Write $\xi_{b,b'}^{\,2}=u/c$, where $u,c$ are positive integers and the fraction is irreducible.
For any integer $h\ge1$, let $\chi_{\text{opt}}$ be a nearest integer to
$h\xi_{b,b'}$. Then:
\begin{align}
    1
    &\leq |uh^2-c\chi_{\text{opt}}^2| \nonumber\\
    &=c\,|h\xi_{b,b'}+\chi_{\text{opt}}|\,|h\xi_{b,b'}-\chi_{\text{opt}}| \nonumber\\
    &\leq
    ch\left(2|\xi_{b,b'}|+\tfrac12\right)
    \|h\xi_{b,b'}\|_{\mathbb Z},
\end{align}
where the first inequality follows from $uh^2-c\chi_{\text{opt}}^2$ being a nonzero integer because $\xi_{b,b'}$ is irrational. Taking the minimum of the resulting positive bounds over the finitely many ordered bin pairs gives a constant $\mu_*>0$ that may depend on $K$ but is independent of $n$ such that
\begin{align}\label{eq:prime_limit_separation}
    h\|h\xi_{b,b'}\|_{\mathbb Z}\geq\mu_*,
    \qquad\forall b\neq b',\quad h\geq1,\quad h\in\mathbb{Z}.
\end{align}

Finally, we transfer this bound to the finite-block coefficient
$\gamma_{b,b'}$.
The omitted tail in~\eqref{eq:prime_gamma_limit}
and the normalization in~\eqref{eq:gamma_def}
each contribute at most $q^n$, giving
\begin{align}\label{eq:prime_gamma_approximation}
    |\gamma_{b,b'}-\overline\gamma_{b,b'}|
    \leq 2q^n.
\end{align}
Let us fix $1<\delta<\alpha/2^R$. Since distance to the nearest integer is $1$-Lipschitz,
for integers $h$ with $1\leq h\leq\delta^n$, we have
\begin{align}
    h\left\|
        h\gamma_{b,b'}\frac{\Delta_b}{\Delta_{b'}}
    \right\|_{\mathbb Z}
    &\geq
    h\|h\xi_{b,b'}\|_{\mathbb Z}
    -h^2\frac{\Delta_b}{\Delta_{b'}}
    |\gamma_{b,b'}-\overline\gamma_{b,b'}| \nonumber\\
    &\geq
    \mu_*-2\sqrt{\frac{p_K}{2}}\,\left(\delta^2q\right)^n.
\end{align}
Since $\delta^2q<1$, the last expression is at least $\mu_\ast/2$ for all sufficiently large $n$, uniformly over the bin pairs.
Taking $\mu=\mu_\ast/2$ proves~\eqref{eq:sign_separation}.
\end{proof}

We note that the proof holds in the limit $n\to\infty$, but the values of $\mu$, $\delta$ and $\alpha$ determine the blocklengths for which condition~\eqref{eq:sign_separation} holds. For example, a small $\mu$ requires a larger blocklength. Thus, the encoding rule does not by itself guarantee good performance at moderate blocklengths.

Another tradeoff in the scheme comes from the value of $\delta$: for larger values of $\delta$, in order for condition~\eqref{eq:sign_separation} to hold we require larger blocklengths, but its error, which decays as $O\left(\delta^{-n}+2^{-nR}\right)$, has a higher exponent of decay.

\section{Linear Embedding Schemes}\label{sec:linear-schemes}
In this section we prove Theorem~\ref{thm:rate_bound_in_low_dimension}. We adopt the notation introduced in the definition of a linear encoder in~\eqref{eq:linear_encoder}.

\subsection{Linear coding - Proof of Theorem~\ref{thm:rate_bound_in_low_dimension}}
The proof is separated into converse and direct parts, and the converse follows from three useful technical lemmas. The proofs of the lemmas appear in Section~\ref{sec:lemmas_proof_converse}.

The channel output can be written as a linear mapping for the embedded message vector and the noise. Substituting the channel inputs $\xx$ from~\eqref{eq:linear_encoder} into the channel \eqref{eq:channel_def_single} gives 
\begin{align} \label{eq:sphere_packing_intuition}
    (I-B)\yy=A\btheta+\vv. 
\end{align}
The matrix $I-B$ is lower triangular with unit diagonal and therefore is invertible. Thus, we can define the lower-triangular matrix $T := (I-B)^{-1}$ to write
\begin{align} \label{eq:y_by_uv}
    \yy=T A\btheta + T \vv.
\end{align}
Similarly, we can write the channel input as 
\begin{align} \label{eq:x_by_uv}
    \xx=TA\btheta+TB\vv.
\end{align}
In the sequel, we use $A$ and $T$ to describe the encoder operation since the equivalent channel in \eqref{eq:y_by_uv} does not depend directly on $B$. Without loss of generality, we assume $\rank A=d_n$, since otherwise the embedding dimension $d_n$ can be reduced to $\rank A$.

Equation~\eqref{eq:sphere_packing_intuition} gives a geometric interpretation of the equivalent channel: each message $m$ corresponds to a point $A\btheta_m\in\im A\subseteq\mathbb{R}^{n}$, and noises can move the transformed output anywhere within a multidimensional ball of radius $\sqrt{nV}$ around that center. In the converse proof we even restrict the noises to $\im{A}$ since the noise part orthogonal to $\im{A}$ can be projected away by the decoder. Looking at~\eqref{eq:x_by_uv} and substituting $\vv=0$, because the input power is averaged over messages, the centers of a fraction of the messages are confined to an ellipsoid. The balls around these centers may overlap, but the decoder can assign each point in their union to only one message. Reliable decoding therefore requires that, on average over all messages, the decoder assign nearly all of each ball's volume to its own message. The volume available to these balls thus limits how many messages the code can distinguish. 

The proof below formalizes this geometric intuition to prove the converse bound:
\subsubsection{Converse Proof}
We begin with the following lemma which gives a volume-based upper bound on the maximal achievable rate of the channel:
\begin{lemma} \label{lem:volumes_based_rate_bound} 
    Let $d_n$ be the message embedding dimension. For any sequence of linear codes \eqref{eq:linear_encoder}, defined by matrices $A,T$, with an achievable rate $R$,  for every $\omega>0$ and sufficiently large $n$, it holds that
    \begin{align} \label{eq:R_geo_bound}
        R\leq \frac 1 n \log\left(\frac{\vold{{\AA_{\omega}} + \VV}}{\vold{\BB_{d_n}\left(\sqrt{nV}\right)}}\right)-\nu_n, 
    \end{align}
    where
    \begin{gather} \label{eq:A_delta_def}
        {\AA_{\omega}}  :=  \left\{\aa\in \mathrm{Im}(A) \,|\, \norm{T\aa}\leq \sqrt{(1+\omega)nP}\right\} ,\\
         \label{eq:V_def} \VV  := \left\{\vv\in \im{A}\mid \norm{\vv}\leq \sqrt{nV}\right\},
    \end{gather}
    and $\nu_n\to 0$.
\end{lemma}
Connecting to the intuitive explanation from before, the set $\AA_\omega$ is the ellipsoid containing a fraction of the centers of messages, and $\VV$ is the noise ball.

The following lemma bounds the volume of $\AA_\omega+\VV$ in \eqref{eq:R_geo_bound} using the volume of~$\AA_\omega$.
\begin{lemma}\label{lem:vol_A_plus_V_bound_by_vol_A}
    For any $\AA_\omega$, we have
    \begin{align} \label{eq:vol_A_and_V_bound_by_A}
        \vold{\AA_\omega+\VV}\leq (1+\tau)^{d_n}\cdot \vold{\AA_\omega}, 
    \end{align}
    where $\tau>0$ is a constant independent of $n$.
\end{lemma} 

The next lemma is our main technical step to bound the volume of $\AA_\omega$.
\begin{lemma}
\label{lem:upper_bound_volume_ellipsoid_A}
    Let $P>V$. Then it holds for every $d_n\leq n$ that:
    \begin{align} \label{eq:vol_A_delta_calc_bound}
        \vold{\AA_\omega}\leq \frac{\kappa_{d_n} \sqrt{(1+\omega)nP}^{d_n}\sqrt{\frac{P}{V}}^n}{\left(\sqrt{\frac{P}{V}}-1\right)^{d_n}}
    \end{align}
\end{lemma}

\begin{proof}[Proof of Theorem \ref{thm:rate_bound_in_low_dimension} (Converse)]
  Fix $P>V$. Suppose that there exists a sequence of linear encoding rules \eqref{eq:linear_encoder} (described by matrices $A,B$) with dimension $d_n=o(n)$ that achieves rate~$R$. Then for sufficiently large $n$ we have the following chain of inequalities
    \begin{align}
        R&\stackrel{(a)}{\leq}\frac 1 n \log\left(\frac{\vold{{\AA_{\omega}} + \VV}}{\vold{\BB_{d_n}\left(\sqrt{nV}\right)}}\right)-\nu_n \nonumber\\
        &\stackrel{(b)}{\leq}\frac 1 n  \log\left(\frac{(1+\tau)^{d_n} \vold{\AA_\omega}}{\kappa_{d_n}\sqrt{nV}^{d_n}}\right)-\nu_n \nonumber\\
        &\stackrel{(c)}{\leq}\frac 1 n\log\left(\frac{(1+\tau)^{d_n}\cdot  \frac{\kappa_{d_n} \sqrt{(1+\omega)nP}^{d_n}\sqrt{\frac{P}{V}}^n}{\left(\sqrt{\frac{P}{V}}-1\right)^{d_n}}}{\kappa_{d_n}\sqrt{nV}^{d_n}}\right)-\nu_n\nonumber \\
        &=\log \left(\sqrt{\frac{P}{V}}\right)+\frac{d_n}{n}\log\left(\frac{(1+\tau)\sqrt{(1+\omega)\frac{P}{V}}}{\sqrt\frac PV -1}\right) -\nu_n
    \end{align}
    where $(a)$ follows from Lemma~\ref{lem:volumes_based_rate_bound}, $(b)$ follows from Lemma~\ref{lem:vol_A_plus_V_bound_by_vol_A} and the formula for the volume of a ball, and $(c)$ follows from Lemma~\ref{lem:upper_bound_volume_ellipsoid_A}.

    Since $d_n=o(n)$ and $\nu_n\to 0$, letting $n\to\infty$ yields:
    \begin{align}
        R\leq \frac{1}{2}\log\left(\frac P V\right).
    \end{align}
    As the bound holds for every achievable rate, we finally get:
    \begin{align} \label{eq:capacity_bound_result}
        C_{\mathtt{FB}}^{\mathtt{LIN}}(P,V)\leq \frac 1 2 \log\left(\frac PV\right). 
    \end{align}

    For $P\leq V$, every scheme that satisfies the power constraint $P\leq V$ also satisfies it for $P'=(1+\varepsilon)V$ for $\varepsilon>0$. Using \eqref{eq:capacity_bound_result} and the monotonicity of the maximal achievable rate, we get:
    \begin{align}
        C_{\mathtt{FB}}^{\mathtt{LIN}}(P,V)\leq C_{\mathtt{FB}}^{\mathtt{LIN}}((1+\varepsilon)V,V)&\leq \frac 1 2 \log(1+\varepsilon),
    \end{align}
    and taking $\varepsilon\to 0^+$ concludes the proof of the converse part.
\end{proof}

\subsubsection{Direct Proof}
In this section we analyze the linear coding scheme that achieves any rate $R<\frac{1}{2}\log\left(\frac PV\right)$ for every $P>V$ and was introduced in Equation~\eqref{eq:scheme_lin}.

Let $R<\frac 1 2 \log\left(\frac PV\right)$, and let us denote the set of message embeddings by $\mcalTheta = \{\theta_m\,|\,m\in\MM\}\subseteq\left[-\frac 12,\frac 12\right]$.

We prove two properties of the scheme: that the error probability tends to $0$ and that it satisfies the power constraint.

The distance between every two consecutive embeddings is:
\begin{align}
    \theta_{m+1}-\theta_m=\frac{1}{\abs{\MM}},
\end{align}
and thus if the distance between the estimator and the correct message is less than $\frac{1}{2\abs{\MM}}$, then the correct message is chosen as the final estimate.

Bounding the distance between the estimator and the original message after $n$ transmissions gives:
\begin{align}
    \abs{\theta-\hat \theta_{n}}&\overset{(a)}=\abs{\frac{1}{g_n}\cdot v_n} \nonumber \\
    \label{eq:bound_dist} &\overset{(b)}\leq \sqrt{n}\cdot \left(\frac{(n+1)V}{nP}\right)^{\frac n2},
\end{align}
where in $(a)$ we substituted the transmitted symbol at each time into the estimator and $(b)$ holds because $\abs{v_n}\leq\sqrt{nV}$. 

For sufficiently large $n$ it holds that:
\begin{align}
    \frac{\abs{\theta-\hat \theta_n}}{\frac{1}{2\abs{\MM}}}&\leq 2\abs{\MM}\cdot \sqrt{n}\cdot \left(\frac{(n+1)V}{nP}\right)^{\frac n2} \nonumber \\
    &=2\sqrt{n}\left(1+\frac 1n\right)^{\frac n 2}\cdot 2^{n\left(R-\frac 1 2 \log\left(\frac PV\right)\right)} \nonumber\\
    &\to 0,
\end{align}
where in the first inequality we used~\eqref{eq:bound_dist}. Thus, for sufficiently large $n$, the distance between the message and the estimator is smaller than $\frac{1}{2\abs{\MM}}$ and the error probability satisfies:
\begin{align}
    \varepsilon_n \leq \sup_{\frac{1}{n}\norm{\vv}^2\leq V}\Pr\left[\abs{\theta_m-\hat \theta_n} \geq  \frac{1}{2\abs{\MM}}\right]=0,
\end{align}
which concludes this part of the proof.

We proceed to prove that the scheme satisfies the power constraint. Let $m\in \MM$ and let $\vv$ be a noise sequence such that $\frac{1}{n}\norm{\vv}^2\leq V$. Then:
\begin{align}
    \frac 1 n\sum_{t=1}^{n}x_t(m,\yy)^2 &\overset{(a)}=\frac 1 n\left(g_1^2\theta_m^2+\sum_{t=2}^{n}\left(\frac{g_t}{g_{t-1}}\cdot v_{t-1}\right)^2 \right) \nonumber \\
    &\overset{(b)}\leq \frac{1}n\left(\frac{nP}{n+1} + \frac{nP}{(n+1)V}\cdot\sum_{t=2}^{n}v_{t-1}^2\right) \nonumber \\
    &\overset{(c)}\leq P
\end{align}
where in $(a)$ we used the values of the estimator and the transmitted symbol, in $(b)$ we used $\theta_m^2\leq 1$ and in $(c)$ we used the fact that the noise is admissible. The fact that the bound holds for every message $m\in\MM$ implies that it holds also on average over the messages, as required.

Combining the two proofs gives~\eqref{eq:C_lin_equal} and concludes the proof of Theorem~\ref{thm:rate_bound_in_low_dimension}.

\begin{remark}    
Note that the described coding scheme achieves zero error. Moreover, it achieves the desired rate with zero error even against a stronger, omniscient adversary that knows the message and the transmitted symbols. A related model of zero-error communication with an omniscient adversary and without feedback was studied by Blachman~\cite[Section~I]{blachman1962}.
\end{remark}

\begin{remark}
Writing the linear scheme in the form of~\eqref{eq:linear_encoder} gives that the corresponding matrices are:
    \begin{align}
        A=\sqrt{V}\cdot \begin{pmatrix}
            \zeta_n^1 \\ \zeta_n^2 \\ \zeta_n^3 \\ \vdots \\ \zeta_n^n 
        \end{pmatrix}, \quad B=\begin{pmatrix}
            0 & & \cdots & & 0 \\
            -\zeta_n & \ddots \\
            -\zeta_n^2  & \ddots & \ddots & & \vdots\\
            \vdots  & \ddots & \ddots & \ddots\\
            -\zeta_n^{n-1} & \cdots & -\zeta_n^2 & -\zeta_n & 0
        \end{pmatrix},\quad  \zeta_n= \sqrt{\frac{nP}{(n+1)V}},
    \end{align}
    and:
    \begin{align}
        T=(I-B)^{-1}=\begin{pmatrix}
            1 & 0 & \cdots & & 0 \\
            -\zeta_n & \ddots & & & 0\\
            0  & \ddots & \ddots & & \vdots\\
            \vdots  & \ddots & \ddots & \ddots & 0\\
            0 & \cdots & 0 & -\zeta_n & 1
        \end{pmatrix}.
    \end{align}
Both $B$ and $T$ are Toeplitz matrices.
\end{remark}

\subsection{Proofs of Lemmas for Theorem~\ref{thm:rate_bound_in_low_dimension}} \label{sec:lemmas_proof_converse}
\begin{proof}[Proof of Lemma \ref{lem:volumes_based_rate_bound}]
    Every decoder $\varphi$ can be defined by disjoint regions $\DD_1,\dots,\DD_{2^{nR}}\subseteq \mathbb{R}^n$ such that $\DD_m = \varphi^{-1}(m)$. For every $m$, let $\btheta_m$ denote its message embedding. We define $\VV_m$ as the set of noise vectors in $\VV$ for which the message $m$ is decoded correctly:
    \begin{align}
        \VV_m&=\left\{\vv\in \VV \ |\ \yy = \xx(m,\vv)+\vv\in {\DD}_m\right\} \nonumber\\
        \label{eq:V_m_different_formulation} &=\left\{\vv\in \VV \ |\ \tilde{y}^n = A\btheta_m+\vv\in \tilde {\DD}_m\right\} ,
    \end{align}
    where $\tilde{y}^n = T^{-1}\yy, \tilde \DD_m=T^{-1}\DD_m$ and we used \eqref{eq:y_by_uv}. Note that because we seek an upper bound on the achievable rate, we are allowed to restrict the noises to the subset $\VV$. 
    
    Note that for any subset of messages $\MM'\subseteq\MM$, the sum $\sum_{m\in\MM'} \mathds{1}_{\VV_m}(\vv)$ is the number of messages among $\MM'$ that decode correctly for a fixed noise vector $\vv$. By the definition of $\varepsilon_n$ in \eqref{eq:worst_case_error_ratio}, for every $\vv\in\VV$, there cannot be more than $\varepsilon_n\cdot  2^{nR}$ messages that decode incorrectly. Thus, for any $\MM'\subseteq\MM$:
    \begin{align} \label{eq:basic_ineq_corr_decoded_bound}
        \abs{\MM'} - \varepsilon_n\cdot  2^{nR}\leq \sum_{m\in\MM'} \mathds{1}_{\VV_m}(\vv) 
    \end{align}

    Because the power constraint~\eqref{eq:power_constraint} is on average, we define the set of messages whose codewords satisfy a power constraint with a small inflation factor $\omega>0$:
    \begin{align} \label{eq:M_delta_def}
        \MM_\omega  :=  \left\{m\in\{1,\dots,2^{nR}\}\mid \norm{TA\btheta_m}^2\leq (1+\omega)nP\right\} .
    \end{align}
    Note that this constraint comes from \eqref{eq:x_by_uv} with the assignment $\vv=0^n$.
    
    We proceed to derive a lower bound on $\abs{\MM_\omega}$ using Markov's inequality. The squared norm $\norm{TA\btheta_M}^2$ is a random variable where $M$ has a uniform distribution over the messages. By choosing $\vv=0^n$ we get a bound on the mean of the random variable:
    \begin{align}
    P &\overset{(a)}\ge \expect_M\left[\frac 1 n \norm{\XX(M,0^n)}^2\right]
    \overset{(b)}= \expect_M\left[\frac{1}{n}\norm{TA\btheta_M}^2\right],
    \end{align}
    where $(a)$ follows from~\eqref{eq:power_constraint} and $(b)$ from~\eqref{eq:x_by_uv}. Then:
    \begin{align} \label{eq:Mdelta_lower_bound}
        \frac{\abs{\MM_\omega}}{2^{nR}}\overset{(a)}=\Pr_M\left(\norm{TA\btheta_M}^2\leq (1+\omega)nP\right)\overset{(b)}\geq \frac{\omega}{1+\omega},
    \end{align}
    where $(a)$ follows from the definition of $\MM_\omega$ in~\eqref{eq:M_delta_def} and the fact that $M$ is uniformly distributed over $\MM$, and $(b)$ from Markov's inequality.

    We choose $\MM'=\MM_\omega$ in \eqref{eq:basic_ineq_corr_decoded_bound}, and use \eqref{eq:Mdelta_lower_bound} to obtain 
    \begin{align}
        \left(\frac \omega{1+\omega} -\varepsilon_n\right)\cdot 2^{nR} \leq \sum_{m\in\MM_\omega}\mathds{1}_{\VV_m}(\vv).
    \end{align}
    Integrating both sides over $\VV$ gives:
    \begin{align}
        \left(\frac{\omega}{1+\omega} -\varepsilon_n\right)\cdot 2^{nR} \cdot \vold{\VV} &\leq \int_{\VV} \sum_{m\in\MM_\omega} \mathds{1}_{\VV_m}(\vv)\, d\vv \nonumber \\
        &\stackrel{(a)}{=}\sum_{m\in\MM_\omega} \vold{\VV_m}  \nonumber\\ 
        &\stackrel{(b)}{=} \sum_{m\in\MM_\omega} \vold{\left(A\btheta_m + \VV\right) \cap \tilde {\DD}_m} \nonumber \\
        &\stackrel{(c)}{=}\vold{ \bigcup_{m\in\MM_\omega}((A\btheta_m + \VV)\cap \tilde {\DD}_m)} \nonumber \\
        &\stackrel{(d)}\leq\vold {\bigcup_{m\in\MM_\omega}(A\btheta_m+\VV)} \nonumber \\
        \label{eq:minkowski_sum_volume_bound} &\stackrel{(e)}\leq\vold {{\AA_{\omega}} + \VV} 
    \end{align}
    where $(a)$ follows from the sum being finite, $(b)$ follows from \eqref{eq:V_m_different_formulation}, $(c)$ follows from the fact that $\tilde {\DD}_m$ are disjoint since ${\DD}_m$ are disjoint and $T^{-1}$ is invertible, $(d)$ follows from taking supersets and $(e)$ from the definitions of $\AA_\omega$ and $\MM_\omega$ in \eqref{eq:A_delta_def} and \eqref{eq:M_delta_def}. Note that the set $\AA_\omega$ contains all possible values of $A\btheta_m$ for messages $m\in \MM_\omega$.
    
 Rearranging \eqref{eq:minkowski_sum_volume_bound} gives the bound in \eqref{eq:R_geo_bound} with $\nu_n  :=  \frac 1 n\log\left(\frac{\omega}{1+\omega}-\varepsilon_n\right)$. Since $R$ is an achievable rate, we have $\varepsilon_n\to 0$, and thus $\nu_n\to 0$.
\end{proof}

\begin{proof}[Proof of Lemma \ref{lem:vol_A_plus_V_bound_by_vol_A}]
    The main idea of the proof is to show that there exists a constant $\tau$ such that $\VV\subseteq \tau\cdot\AA_\omega$. By the definition of $\AA_\omega$ in \eqref{eq:A_delta_def}, we have
    \begin{align}
        \AA_\omega &= \left\{z^n\in\mathbb{R}^{n}\,|\,\norm{Tz^n}\leq \sqrt{(1+\omega)nP}\right\}\cap \mathrm{Im}(A) \nonumber\\
        \label{eq:A_delta_2nd_def} &=\left(T^{-1}\cdot \BB_n\left(\sqrt{(1+\omega)nP}\right)\right)\cap \mathrm{Im}\left(A\right), 
    \end{align}
    where the second equality follows since $T$ is invertible. On the other hand, we have by \eqref{eq:V_def} that $     \VV=\BB_n\left(\sqrt{nV}\right)\cap \im{A}. $
    
    We next show that there exists a constant $\tau$ such that:
    \begin{align} \label{eq:ball_ellipsoid_inclusion}
        \BB_n\left(\sqrt{nV}\right)\subseteq \tau\cdot \left(T^{-1}\cdot \BB_n\left(\sqrt{(1+\omega)nP}\right)\right). 
    \end{align}
    By intersecting both sides of \eqref{eq:ball_ellipsoid_inclusion} with $\im{A}$, we get $\VV\subseteq \tau\cdot\AA_\omega$ as claimed. Looking at \eqref{eq:ball_ellipsoid_inclusion}, the set on the right-hand side is an ellipsoid and its minimal radius is $\tau\cdot \sigma_n(T^{-1})\sqrt{(1+\omega)nP}$. Therefore, for the inclusion to hold $\tau$ must satisfy:
    \begin{align}
        \sqrt{nV}\leq \tau\cdot \sigma_n(T^{-1})\sqrt{(1+\omega)nP},
    \end{align}
    or equivalently, using $\sigma_n(T^{-1})=1/\sigma_1(T)$:
    \begin{align} \label{eq:sing_val_bound_usage}
        \tau&\geq\frac{\sigma_1(T)\sqrt{nV}}{\sqrt{(1+\omega)nP}}.
    \end{align}
    
    Next, we want to bound $\sigma_1(T)$. Using the power constraint \eqref{eq:power_constraint} with \eqref{eq:x_by_uv} and looking at two negated admissible noises $\pm \vv$, we get:
    \begin{align}
        \expect\left[\frac 1 n \norm{TA\btheta_M\pm TB\vv }^2\right] &= \frac 1 n \cdot \expect\left[\norm{TA\btheta_M}^2\pm 2\langle TA\btheta_M,TB\vv\rangle+\norm{TB\vv}^2\right] \nonumber\\
        &\leq P,
    \end{align}
    and adding the inequalities and removing the first nonnegative term gives:
    \begin{align} \label{eq:sum_pm_noise_power}
        \frac 1 n\norm{TB\vv}^2\leq P. 
    \end{align}
    We can now use $TB = T-I$ and $\norm{\vv}^2\leq nV$ to obtain the bound
    \begin{align} \label{eq:max_sing_T_minus_I}
        \sigma_1\left(T-I\right) \leq \sqrt{\frac{P}{V}}. 
    \end{align}
    and note that $\sigma_1\left(T\right)\leq \sigma_1(I)+\sigma_1(T-I)$ to get $\sigma_1(T)\leq 1+\sqrt{\frac PV}$.
    
    Now, looking at the expression from \eqref{eq:sing_val_bound_usage}, applying the bound on $\sigma_1(T)$ and taking $\omega=0$ as a lower bound, we can see that:
    \begin{align}
        \frac{\sigma_1(T)\sqrt{nV}}{\sqrt{(1+\omega)nP}}
        \leq 1+\sqrt\frac{V}{P}
    \end{align}
    and thus it is sufficient to take $\tau=1+\sqrt{\frac{V}{P}}$ which is independent of $n$ and get that $\VV\subseteq \tau\cdot\AA_\omega$ for every $\omega\geq 0$.
    
    Finally, using that inclusion, the fact that $\AA_\omega$ is convex and that it includes the origin $0^n$, we get:
$      \AA_\omega+\VV\subseteq \AA_\omega +\tau\AA_\omega\subseteq (1+\tau)\AA_\omega$,     and taking the $d_n$-dimensional volumes of both sides gives \eqref{eq:vol_A_and_V_bound_by_A}.
\end{proof}

\begin{proof}[Proof of Lemma \ref{lem:upper_bound_volume_ellipsoid_A}]
    We begin by proving that: 
    \begin{align} \label{eq:A_delta_is_ellipsoid}
        \AA_\omega=T^{-1}Q\cdot \BB_{d_n}\left(\sqrt{(1+\omega)nP}\right), 
    \end{align} 
    where $Q \in\mathbb{R}^{n\times d_n}$ is a matrix with orthonormal columns whose image is $\im{TA}$. Such a matrix exists by choosing an orthonormal basis of $\im{TA}$, which has dimension $d_n$ because $T$ is invertible and $\rank A=d_n$.

    Looking at \eqref{eq:A_delta_2nd_def} and using the invertibility of $T$, we get:
    \begin{align}
        T\AA_\omega=\BB_n\left(\sqrt{(1+\omega)nP}\right)\cap\im{TA}.
    \end{align}
    Since $Q^\top Q=I_{d_n}$, we have that $Q$ preserves norms, and hence by mutual inclusion:
    \begin{align}
        \BB_n\left(\sqrt{(1+\omega)nP}\right)\cap\im{TA}=Q\BB_{d_n}\left(\sqrt{(1+\omega)nP}\right),
    \end{align}
    and applying $T^{-1}$ proves \eqref{eq:A_delta_is_ellipsoid}.
    The specific matrix $Q$ is not relevant for the calculations because as we will see, we remove the dependence on it using the Poincaré separation theorem. This also implies that specific entries of $A$ are immaterial.
    Next, we bound the volume of $\AA_\omega$. Applying the formula for volume change under linear transformation on \eqref{eq:A_delta_is_ellipsoid} gives:
    \begin{align} \label{eq:vol_A_delta_det}
        \vold{{\AA_{\omega}}} = \sqrt{\det\left(Q^\top T^{-\top} T^{-1} Q\right)}\cdot \vold{\BB_{d_n}\left({\sqrt{(1+\omega)nP}}\right)}. 
    \end{align}
    Because the argument of the determinant is a symmetric $d_n\times d_n$ matrix, it has $d_n$ real eigenvalues and its determinant can be calculated by taking their product:
    \begin{align}
        \det\left(Q^\top T^{-\top} T^{-1} Q\right) &= \prod_{i=1}^{d_n} \lambda_i\left(Q^\top T^{-\top} T^{-1} Q\right) \nonumber \\
        &\overset{(a)}\leq \prod_{i=1}^{d_n} \lambda_i\left(T^{-\top} T^{-1}\right) \nonumber \\
        &\overset{(b)}{=} \left(\prod_{i=1}^{d_n}\sigma_i(T^{-1})\right)^2 \nonumber \\
        &\overset{(c)}=\left(\prod_{i=1}^{d_n}\sigma_i(G^{-1}\cdot GT^{-1})\right)^2 \nonumber \\
        \label{eq:prod_singular_bound} &\overset{(d)}{\leq} \frac{1}{\sigma_n(G)^{2d_n}}\cdot  \left(\prod_{i=1}^{d_n}\sigma_i(GT^{-1})\right)^2 
    \end{align}
    where the step marked by $(a)$ uses the Poincaré separation theorem, $(b)$ uses the relation between eigenvalues and singular values: $\lambda_i(T^{-\top}T^{-1})=\sigma_i^2(T^{-1})$. In step $(c)$ we defined two $n\times n$ matrices:
    \begin{align}
        L :=  T-I,\quad  G := \sqrt{\frac{P}{V}} I +\sqrt{\frac{V}{P}}L.
    \end{align}
    such that $L$ is strictly lower triangular (because $T$ has unit diagonal) and $G$ is an invertible lower triangular matrix with $\sqrt{\frac{P}{V}}$ on the diagonal. Step $(d)$ uses the fact that for every two matrices $U,W$: $\sigma_i(UW)\leq \sigma_1(U)\cdot \sigma_i(W)$ and the equality: $\sigma_1(G^{-1})=1/\sigma_n(G)$.
    
    Next, in order to bound the product in \eqref{eq:prod_singular_bound}, we want to prove that $\norm{GT^{-1}\aa}^2 -\norm{\aa}^2 \geq 0$ for every $\aa\in\mathbb{R}^n$ and thus all the singular values of $GT^{-1}$ are at least $1$. Looking at that expression, we note that for every $\aa\in\mathbb{R}^n$:
    \begin{align}
        \norm{GT^{-1}\aa}^2 -\norm{\aa}^2&=(\aa)^{\top}T^{-\top}(G^\top G-T^{\top}T)T^{-1}\aa \nonumber \\
        \label{eq:psd_matrix_equalities} &=\left(\frac PV -1\right)\cdot (\zz)^\top \left(I-\frac VP\cdot L^\top L\right)\zz 
    \end{align}
    where in the second equality we denoted $\zz=T^{-1}\aa$. The set of eigenvalues of the matrix $I-\frac VP\cdot L^\top L$ is:
    \begin{align}
        \left\{1-\frac VP\cdot \lambda \where \lambda\text{ is an eigenvalue of } L^\top L\right\}
    \end{align}
    and the eigenvalues of $L^\top L$ are at most $P/V$, because:
    \begin{align}
        \lambda_i(L^\top L) =\sigma_i^2(L)=\sigma_i^2(T-I)\overset{(\star)}{\leq} \frac{P}{V},
    \end{align}
    where in $(\star)$ we used \eqref{eq:max_sing_T_minus_I}. Thus, all the eigenvalues of $I-\frac VP\cdot L^\top L$ are nonnegative and the matrix is positive semidefinite, which in turn means that \eqref{eq:psd_matrix_equalities} is nonnegative, as we wanted.

    Using that in \eqref{eq:prod_singular_bound} gives:
    \begin{align}
        \det\left(Q^\top T^{-\top} T^{-1} Q\right)&\leq \frac{1}{\sigma_n(G)^{2d_n}}\cdot \left(\prod_{i=1}^{n}\sigma_i(GT^{-1})\right)^2  \nonumber\\
        &\stackrel{(a)}{\leq } \frac{1}{\left(\sqrt{\frac{P}{V}}-1\right)^{2d_n}}\cdot \left(\det(GT^{-1})\right)^2  \nonumber\\
        &= \frac{1}{\left(\sqrt{\frac{P}{V}}-1\right)^{2d_n}}\cdot\left(\frac{\det G}{\det T}\right)^2 \nonumber\\
        \label{eq:prod_singular_values_bound} &\stackrel{(b)}{=} \frac{1}{\left(\sqrt{\frac{P}{V}}-1\right)^{2d_n}}\cdot\sqrt{\frac{P}{V}}^{2n} 
    \end{align}
    where the step marked by $(a)$ follows by recalling that the product of the singular values of a matrix equals the absolute value of its determinant and noting that for every $\aa\in\mathbb{R}^n$:
    \begin{align}
        \norm{G\aa}&=\norm{\sqrt{\frac{P}{V}} \aa+\sqrt{\frac{V}{P}} L\aa} \nonumber\\
        &\geq \sqrt{\frac{P}{V}} \norm{\aa}- \sqrt{\frac{V}{P}} \norm{L\aa} \nonumber\\
        \label{eq:G_sing_n_bound} &\overset{(\star)}{\geq} \left(\sqrt{\frac{P}{V}} -1\right)\norm{\aa} 
    \end{align}
    where the inequality marked by $(\star)$ follows from \eqref{eq:max_sing_T_minus_I} and the definition of $L$, and $(b)$ follows from the matrices $G$ and $T^{-1}$ being lower triangular and thus their determinants are the product of their diagonal entries:
    \begin{align}
        \det G=\sqrt\frac PV^n,\quad \det T=1
    \end{align}
    
    Plugging \eqref{eq:prod_singular_values_bound} into \eqref{eq:vol_A_delta_det} and using the formula for the volume of a ball gives the desired result \eqref{eq:vol_A_delta_calc_bound}.
\end{proof}

\section{Conclusions}
\label{sec:conclusions}

We characterized the feedback capacity of the additive channel with bounded power and bounded-energy noise, showing that feedback increases capacity when $P<V$ and leaves it unchanged otherwise. Our main contribution is the Signed--SK scheme, which modifies the SK coding rule through bin-dependent sign coefficients. This construction achieves every rate below capacity. Since the scheme uses a one-dimensional message embedding, a natural direction for future work is to investigate whether higher-dimensional embeddings can improve the decay of the error probability. An interesting question for future work is whether Signed--SK can satisfy a per-message power constraint while maintaining the exponential decay of the error probability at all rates below capacity.

We also established limitations of linear feedback coding schemes with message embeddings in $\mathbb{R}^{d_n}$ when $d_n=o(n)$, showing that such schemes cannot achieve capacity. This family of coding rules includes the SK scheme, and thus it cannot achieve the feedback capacity.

Our converse exploits the interaction between linearity and feedback to obtain a geometric bound on the achievable rate. Another question for future work may be to extend this method to channels with power-bounded noisy feedback $w^n$. In this case, the transformed channel is $(I-B)\yy=A\btheta_m+v^n+Bw^n$ and thus the translation of $A\btheta_m$ is constrained by the Minkowski sum of a ball and an ellipsoid.

\section*{Acknowledgment}
The authors used Codex (OpenAI) and Claude (Anthropic) to assist with refinement of proof arguments, generation of figures, and the paper writing. The authors take full responsibility for the content of this paper.

\bibliographystyle{IEEEtran}
\bibliography{references}

\appendices
\newpage
\section{No-Feedback Capacity} \label{apx:csiszar_avg}
In this appendix we prove the capacity in Equation~\eqref{eq:csiszar_avg}. The proof is split into three parts depending on the relation between $P$ and $V$. For $P>V$, the converse is a result of the proof in Appendix~\ref{apx:channel_capacity}, and the achievability follows from Csisz\'ar and Narayan’s original achievability proof in~\cite{csiszar-narayan1991} (because any code that satisfies the per-message power constraint also satisfies the average power constraint). For $P=V$, the converse is derived from the proof in Appendix~\ref{apx:channel_capacity}, and the direct is shown in Appendix~\ref{apxsubsec:direct_PV} below. For $P<V$, we claim that the capacity is $0$, so only a converse is needed; this is provided in Appendix~\ref{apxsubsec:converse_P_less_V}.

\subsection{Direct for No-Feedback Capacity at $P=V$} \label{apxsubsec:direct_PV}
In this appendix we prove that every rate $R<\frac12\log(2)$ is achievable for the channel with an average power constraint, no feedback, and $P=V$.

\begin{proof}
Let $P=V$ and $0<\varepsilon\leq 1$, and fix any rate $R<\frac12\log\left(1+\frac PV\right)=\frac12\log (2)$. By Csisz\'ar and Narayan~\cite[Theorem~2]{csiszar-narayan1991}, there exists a sequence of codes with rates smaller than $\frac12\log (2)$ such that the power of each message is $\left(1+\frac{1}{3}\varepsilon\right)V$ and its error probability is $\varepsilon_n\to 0$.

Let us construct a new code, made out of the union of the original code and $\left\lceil \frac{1}{3}\varepsilon\abs{\MM}\right\rceil$ new dummy messages with codeword $0$. The set of dummy messages is denoted by $\mathcal{M}_{\mathrm{dum}}$. The decoder is retained.

The average power of the new code is:
\begin{align}
    \frac 1 n\expect_{M}\left[ \norm{x(M)}^2\right] = \frac{\left(1+\frac{1}{3}\varepsilon\right)V\abs{\MM}}{\abs{\MM}+\left\lceil \frac{1}{3}\varepsilon\abs{\MM}\right\rceil}\leq \frac{\left(1+\frac{1}{3}\varepsilon\right)V}{1+\frac{1}{3}\varepsilon}=P,
\end{align}
as required.

For the error probability,
\begin{align} \label{eq:er}
    \Pr\left(\hat M\neq M\right) = \frac{\Pr\left(\hat M\neq M \where M\notin \mathcal{M}_{\mathrm{dum}}\right) \cdot \abs{\MM} + \left\lceil \frac{1}{3}\varepsilon\abs{\MM}\right\rceil}{\abs{\MM}+\left\lceil \frac{1}{3}\varepsilon\abs{\MM}\right\rceil} \leq\varepsilon_n+\frac{1}{3}\varepsilon+\frac{1}{\abs{\MM}} \leq \varepsilon,
\end{align}
where the last inequality is correct for sufficiently large $n$.

To recover the original number of messages, we retain the $2^{nR}$
lowest-power messages and reassign discarded decoder outputs to an
arbitrary retained message. This preserves the average power constraint
and increases the error probability by at most a factor of two.

Thus, for every $0<\varepsilon\leq 1$ and all sufficiently large $n$,
there exists a code of rate $R$ satisfying the average power constraint
with error probability at most $2\varepsilon$. Since $\varepsilon$ is
arbitrary, every rate $R<\frac{1}{2}\log(2)$ is achievable.
\end{proof}

\subsection{Converse for No-Feedback Capacity at $P<V$} \label{apxsubsec:converse_P_less_V}
In this appendix we show that no positive rate is achievable for the channel with an average power constraint, no feedback, and $P<V$.

\begin{proof}
Let $P<V$, and let us assume, for a contradiction, that there exists a sequence of coding schemes that achieve a positive rate $R$ with error probability $\varepsilon_n\to 0$. We prove that in this case, there is a code with per-message power bounded by $V$ that achieves a positive rate, which contradicts  the result of Csisz\'ar and Narayan~\cite[Theorem~2]{csiszar-narayan1991}.

From Markov's inequality, the number of messages with power smaller than $V$ is at least $\left(1-\frac PV\right)\abs{\MM}$. We construct a new code that retains only the messages with codewords that have power smaller than $V$ and retains the original decoder (any estimate outside the retained message set is set to an arbitrary retained message). The new code satisfies the per-message power constraint for $P=V$. The error probability of the new code satisfies:
\begin{align}
    \varepsilon_n'\leq \frac{\varepsilon_n\cdot \abs{\MM}}{\left(1-\frac PV\right)\abs{\MM}}=\frac{V \varepsilon_n}{V-P}\to 0. 
\end{align}
The rate of the new coding scheme is
\begin{align}
    R'\geq \frac{\log \left(\left(1-\frac PV\right)\abs{\MM}\right)}{n} \to R >0,
\end{align}
which contradicts the result of Csisz\'ar and
Narayan~\cite[Theorem~2]{csiszar-narayan1991}, according
to which the no-feedback capacity under a per-message
power constraint is zero when $P=V$.
\end{proof}

\section{Proof of Proposition \ref{prop:capacity_bound}: Converse Bound} \label{apx:channel_capacity}
In this appendix we prove Proposition~\ref{prop:capacity_bound}, which bounds the capacity of the channel.

\begin{proof} [Proof of Proposition~\ref{prop:capacity_bound}]
    Fix $P,V>0$ and a coding scheme that achieves rate $R$ with error probability $\varepsilon_n\to0$. In what follows, we show that such a scheme can be applied to the corresponding AWGN channel (with expected power constraint) and retain error probability tending to zero. Thus, its rate cannot be greater than the capacity of the AWGN channel proving the desired claim.

    In the AWGN channel the noise can exceed the bound in~\eqref{eq:noise_bound}. Thus, in order to make the scheme valid for the AWGN channel, we need to modify it to accept such noises. The modified coding scheme will be as follows:
    \begin{align}
        \tilde x_t(m,v^{t-1})=
        \begin{cases}
            x_t(m,v^{t-1}), & \sum_{k=1}^{t-1}v_k^2\leq nV,\\
            0, & \sum_{k=1}^{t-1}v_k^2>nV.
        \end{cases}
    \end{align}
    Note that the encoder can compute $v^{t-1}$ due to the feedback. Also, the new scheme agrees with the original scheme if the noise sequence satisfies~\eqref{eq:noise_bound}.

    Next, we prove that the new scheme satisfies the power constraint of the AWGN channel. Let $\vv$ be some noise sequence and let $t_0$ be the first index for which $\sum_{k=1}^{t_0} v_k^2>nV$, or set $t_0=n$ if no such index exists. The modified encoder follows the original encoder until time $t_0$ and transmits zero afterward. Thus:
    \begin{equation}
        \expect_M\left[\frac{1}{n}\sum_{k=1}^n \widetilde X_k(M,v^{k-1})^2\right]
        = \expect_M\left[\frac{1}{n}\sum_{k=1}^{t_0} X_k(M,\bar v^{k-1})^2\right] \leq P,
    \end{equation}
    where the vector $\bar{v}^n$ agrees with $\vv$ until time $t_0-1$ and has zero entries afterwards, and thus it is admissible, which yields the last inequality.
    Thus the new encoder satisfies the message-averaged power constraint for every noise sequence, including those outside the admissible ball.

    Now we proceed to bound the error of this modified scheme for the AWGN channel. Assuming that the noise samples $Z_1,\dots,Z_n$ are independent and have a Gaussian distribution $\mathcal{N}(0,V')$ for some $V'<V$, we can use the law of total probability and get:
    \begin{equation}
        \Pr_{M,Z^n}\left(\hat M\neq M\right)\leq \varepsilon_n+\Pr_{Z^n}\left(\norm{Z^n}^2> nV\right)\to 0,
    \end{equation}
    where in the last step we used the fact that $\Pr_{Z^n}\left(\norm{Z^n}^2> nV\right)\to 0$ and that $\varepsilon_n\to 0$.

    Lastly, we bound the achievable rate of the code for the AWGN channel. Let $\varepsilon'_n\to0$ denote the modified code's AWGN error probability. Then we get:
    \begin{align}
        (1-\varepsilon'_n)\log\abs{\MM}
        &\overset{(a)}\leq I(M;Y^n)+1 \nonumber\\
        &\overset{(b)}=\sum_{t=1}^n\bigl[h(Y_t\mid Y^{t-1})-h(Z_t)\bigr]+1 \nonumber\\
        &\overset{(c)}\leq\frac12\sum_{t=1}^n\log\left(1+\frac{\expect_{M,Z^n}\left[\widetilde X_t^2\right]}{V'}\right)+1 \nonumber\\
        &\overset{(d)}\leq\frac n2\log\left(1+\frac P{V'}\right)+1.
    \end{align}
    Here, $(a)$ follows from Fano's inequality; $(b)$ follows from the chain rule, $(c)$ follows by removing conditioning and using Gaussian maximal entropy and independence of the current input and noise; and $(d)$ follows from concavity of the logarithm and the power constraint averaged over messages and noise. Dividing by $n$, letting $n\to\infty$, and then taking $V'\to V$ gives $R\leq\frac12\log\left(1+\frac PV\right)$, as required.
\end{proof}
\end{document}